\documentclass[11pt]{article}
\usepackage[a4paper, margin=2.5cm]{geometry}
\usepackage[T1]{fontenc}
\usepackage{lmodern}
\usepackage{microtype}
\usepackage{amsmath,amssymb,amsthm,mathtools}
\usepackage{enumitem}
\usepackage{booktabs}
\usepackage{array}
\usepackage{tikz}
\usetikzlibrary{calc,positioning,matrix,decorations.pathreplacing,arrows.meta}
\usepackage{subcaption}
\author{} %
\usepackage{authblk}
\usepackage{xcolor}
\usepackage{hyperref}
\hypersetup{
    colorlinks,
    linkcolor = {red!60!black},
    citecolor = {green!60!black},
    urlcolor  = {blue!60!black},
    pdftitle  = {An FPT 2-approximation algorithm for clique-width},
    pdfauthor = {O-joung Kwon},
}

\usepackage{keytheorems}
\usepackage{zref-clever}
\zcsetup{cap=true}
\newkeytheorem{theorem}[name=Theorem,parent=section,refname={Theorem,Theorems}, Refname={Theorem,Theorems}]
\newkeytheorem{lemma,proposition,corollary}[sibling=theorem]
\newkeytheorem{problem}[name=Problem,sibling=theorem,refname={Problem,Problems},Refname={Problem,Problems}]
\newkeytheorem{conjecture}[sibling=theorem,refname={Conjecture,Conjectures},Refname={Conjecture,Conjectures}]
\newkeytheorem{claim}[refname={Claim,Claims},Refname={Claim,Claims}]
\newkeytheorem{definition,remark}[sibling=theorem,style=definition]

\newenvironment{clproof}{\begin{list}{}{%
    \setlength{\leftmargin}{5mm}%
    }\item {\it Proof.} }{\hfill$\lozenge$\end{list}\medskip}

\newcommand\cw{\operatorname{cw}}
\newcommand\mw{\operatorname{mw}}

\newcommand\wdt{\operatorname{width}}
\newcommand\recordbound{c_{\ref{lem:aggregate}}}
\newcommand\blockbound{c_{\ref{lem:blockshuffle}}}

\definecolor{colA}{HTML}{2B7BB9}
\definecolor{colB}{HTML}{E08E2B}
\newcommand{\triA}[2]{\draw[fill=colA!45] (#1,#2) -- ++(-0.28,-0.56) -- ++(0.56,0) -- cycle;}
\newcommand{\triB}[2]{\draw[fill=colB!50] (#1,#2) -- ++(-0.28,-0.56) -- ++(0.56,0) -- cycle;}
\newcommand{\triM}[2]{\fill[colA!45] (#1,#2) -- ++(-0.28,-0.56) -- ++(0.28,0) -- cycle;
  \fill[colB!50] (#1,#2) -- ++(0,-0.56) -- ++(0.28,0) -- cycle;
  \draw (#1,#2) -- ++(-0.28,-0.56) -- ++(0.56,0) -- cycle;}
\newcommand{\bigtriM}[2]{\fill[colA!45] (#1,#2) -- ++(-0.45,-0.8) -- ++(0.45,0) -- cycle;
  \fill[colB!50] (#1,#2) -- ++(0,-0.8) -- ++(0.45,0) -- cycle;
  \draw (#1,#2) -- ++(-0.45,-0.8) -- ++(0.9,0) -- cycle;}
\tikzset{
  mk/.style={fill=black,inner sep=2.3pt,minimum size=0pt},
  pn/.style={circle,fill=black!45,inner sep=1.6pt},
  inode/.style={circle,fill=black,inner sep=1.5pt},
}

\title{An FPT $2$-approximation algorithm for clique-width}

\author[1,2]{O-joung Kwon\thanks{O.~Kwon is supported by the National Research Foundation of Korea (NRF) grant funded by the Ministry of Science and ICT (No.~\mbox{RS-2023-00211670}) and the Institute for Basic Science \mbox{(IBS-R029-C1)}.}}
\affil[1]{Department of Mathematics, Hanyang University, Seoul, South Korea}
\affil[2]{Discrete Mathematics Group, Institute for Basic Science (IBS), Daejeon, South Korea}
\affil[ ]{\small\textit{Email address:} \texttt{ojoungkwon@hanyang.ac.kr}.}

\date{\today}

\begin{document}
\maketitle

\begin{abstract}
We present an algorithm that, given an $n$-vertex graph $G$ and an integer $k>0$, runs in time $2^{O(k^{10})}n^2$ and either correctly reports that the clique-width of $G$ is larger than $k$ or constructs a clique-expression for $G$ with at most $2k$ labels.
This is the first fixed-parameter algorithm to approximate clique-width within a constant factor. The previous best bound, obtained via rank-width, was $2^{k+1}-1$ labels.
We obtain this approximation by giving an exact fixed-parameter algorithm for module-width.
\end{abstract}

\section{Introduction}\label{sec:intro}
Clique-width, introduced by Courcelle and Olariu~\cite{CO}, measures how many labels are needed to construct a graph from individual labeled vertices.
The underlying graph operations already appeared in the work of Courcelle, Engelfriet, and Rozenberg~\cite{CER} on hypergraph grammars.
Starting from labeled vertices, a \emph{clique-expression} builds a graph by taking disjoint unions, adding all edges between two label classes, and renaming labels. The \emph{clique-width} of a graph $G$, denoted by $\cw(G)$, is the minimum number of labels needed to build $G$ in this way (see \zcref{sec:clique-width} for the formal definition).

Many problems that are hard in general become efficiently solvable on graphs of bounded clique-width.
Courcelle, Makowsky, and Rotics~\cite{CMR} showed that, for fixed $k$, any fixed $\mathrm{MSO}_1$ sentence can be checked in linear time on a graph given by a clique-expression with at most $k$ labels.
We refer the reader to~\cite{BergKante,BK21,BKK,BojKrST,BojKrCOCT,BojKrFVS,EGW,FGLS14,HK,KR} for further algorithmic applications of clique-width.
To apply these algorithms when only the graph is given, we need an efficient way to construct a clique-expression with few labels.

Fellows, Rosamond, Rotics, and Szeider~\cite{FRRS} showed that deciding whether $\cw(G)\le k$ is NP-complete when $k$ is part of the input. Corneil, Habib, Lanlignel, Reed, and Rotics~\cite{CHLRR} gave a polynomial-time algorithm for recognizing graphs of clique-width at most three. Yamazaki~\cite{Yamazaki} ruled out polynomial-time constant-factor approximations for clique-width under the Small Set Expansion Hypothesis. Bonnet~\cite{Bonnet} proved the same hardness under $\mathrm{P}\ne\mathrm{NP}$, even for cubic bipartite graphs.

A parameterized problem with parameter $k$ is \emph{fixed-parameter tractable} (FPT) if it can be solved in time $f(k)n^{O(1)}$ for a computable function $f$, and it belongs to \emph{XP} if it can be solved in time $n^{f(k)}$. Oum and Seymour~\cite{OS} gave the first FPT-time approximation of clique-width, through rank-width. Hlin\v{e}n\'y and Oum~\cite{HO} gave an exact FPT algorithm for rank-width, and Korhonen and Soko{\l}owski~\cite{KS} later obtained an almost-linear running time in the input size for fixed rank-width. Applying Oum and Seymour's conversion to an optimal rank decomposition gives a clique-expression with at most $2^{k+1}-1$ labels whenever $\cw(G)\le k$.

It has long been an open question whether one can improve on this exponential approximation ratio in FPT time.
Oum, S{\ae}ther, and Vatshelle~\cite{OSV} explicitly raised this question in 2014.
Several authors subsequently discussed whether clique-width could be approximated within a constant factor~\cite{BergThesis,BergKante,BK21,BKK,Furer}.
As a first step, Hegerfeld and Kratsch~\cite{HK} suggested seeking an FPT algorithm with a subexponential approximation ratio.

We resolve this question by giving an FPT $2$-approximation algorithm for clique-width.

\begin{theorem}\label{thm:cw}
Given an $n$-vertex graph $G$ and an integer $k\ge1$, one can in time $2^{O(k^{10})}n^2$ either correctly report that $\cw(G)>k$ or construct a clique-expression with at most $2k$ labels.
\end{theorem}

We prove \zcref{thm:cw} by giving an exact FPT algorithm for module-width (see \zcref{sec:module-width} for its definition). We write $\mw(G)$ for the module-width of a graph $G$. Lanlignel~\cite{Lanlignel} outlined an equivalent notion in terms of $k$-module decompositions, and Rao~\cite{Rao} formalized the parameter.\footnote{Rao called this parameter \emph{modular-width}. We use \emph{module-width} to avoid confusion with the different parameter now commonly called \emph{modular-width}.}
Rao also showed that $\mw(G)\le\cw(G)$ and that any layout certifying $\mw(G)\le k$ can be converted into a clique-expression for $G$ with at most $2k$ labels (see \zcref{prop:rao}).
Thus, \zcref{thm:cw} follows directly from \zcref{thm:mw}.

\begin{theorem}\label{thm:mw}
Given an $n$-vertex graph $G$ and an integer $k\ge1$, one can decide whether $\mw(G)\le k$ in time $2^{O(k^{10})}n^2$ and, if so, output a layout of $G$ of width at most $k$. 
\end{theorem}

Vatshelle~\cite[Open Problem~7]{Vatshelle} asked whether, given a graph of module-width $k$, one can construct a layout of width $O(k)$ in time $2^{O(k)}n^{O(1)}$. Dupr\'e la Tour, Lafond, and Ndiaye~\cite{DLN} listed even membership in XP for recognizing module-width as an open question. \zcref{thm:mw} settles the recognition question. Whether the single-exponential running time in Vatshelle's question can be achieved remains open.

\paragraph*{Overview of the proof of \zcref{thm:mw}}\label{sec:overview}

A \emph{layout} of a graph $G$ is a rooted full binary tree whose leaves are the vertices of $G$. Each node of a layout defines a \emph{cluster}, the set of leaves in the subtree rooted at that node. The \emph{out complexity} $q_G(S)$ of a set $S$ of vertices in $G$ counts the distinct neighborhoods outside $S$ among vertices of $S$. The \emph{width} of a layout $T$, denoted by $\wdt(T)$, is the maximum of $q_G(S)$ over its clusters $S$.
The \emph{module-width} of $G$ is the minimum width of a layout of $G$.

We prove \zcref{thm:mw} by iterative compression~\cite[Ch.~4]{CFK}. We insert the vertices one at a time, maintaining a layout of width at most $k$ for the current induced subgraph. If no such layout exists, we can stop, since module-width does not increase when taking induced subgraphs.

Suppose we have a layout of $G-v$ of width at most $k$. To insert $v$, we introduce a new root whose two children are the root of the given layout and a new leaf corresponding to $v$. Each class of vertices with the same external neighborhood in an old cluster splits into at most two classes according to adjacency to $v$. This gives an \emph{input layout} $T$ of width at most $2k$. In the compression step, we want to find a \emph{target layout} $U$ of width at most $k$ for $G$, or determine that such a layout does not exist.

We search for $U$ by dynamic programming on $T$. We place the nodes of $U$ on $T$, fixing each leaf and routing each edge of $U$ along the path between the positions of its endpoints (see \zcref{fig:placement} for an example). At a rooted subtree of $T$, we must keep track of the edges of $U$ with exactly one endpoint placed inside it. We want to bound their number by a function of $k$.

Let $X$ be the leaf set of this subtree. Deleting these edges of $U$ separates the leaves in $X$ from those outside $X$. We write $\lambda_U(X)$ for the minimum size of a set $D\subseteq E(U)$ such that no component of $U-D$ contains both a leaf in $X$ and a leaf in $V(G)\setminus X$. By \zcref{lem:routing}, if $\lambda_U(X)\le p$ for every cluster $X$ in $T$, then we can place $U$ on $T$ so that each edge of $T$ carries at most $p$ routes and each node of $T$ hosts at most $3p+1$ nodes of $U$.

The following theorem shows that if $\mw(G)\le k$, then we can choose a single layout $U$ of width at most $k$ with $\lambda_U(X)=O(k^4)$ for every cluster $X$ in the input layout $T$.
The \emph{cut rank} of $X$ is the rank over $\mathbb F_2$ of the adjacency matrix between $X$ and $V(G)\setminus X$. For each cluster $X$ in $T$, this matrix has $q_G(X)\le 2k$ distinct rows, so we can take $r=2k$ in the theorem.

\begin{theorem}\label{thm:normal}
There is a function $p(k,r)=O((r+1)k^3)$ with the following property.
Let $k\ge 1$ and $r\ge 0$ be integers, and let $T$ and $O$ be layouts of a graph $G$. If $\wdt(O)\le k$ and every cluster in $T$ has cut rank at most $r$, then $G$ has a layout $U$ with
\begin{itemize}
\item $\wdt(U)\le k$, and
\item $\lambda_U(X)\le p(k,r)$ for every cluster $X$ in $T$.
\end{itemize}
\end{theorem}

We prove \zcref{thm:normal} in three steps, adapting the dealternation strategy of Boja\'nczyk and Pilipczuk~\cite{BP} and Korhonen and Soko{\l}owski~\cite{KS}. In \zcref{sec:rectangle}, we establish an additive identity for out complexity that helps us keep the width at most $k$ as we modify $O$. In \zcref{sec:mixed-minima}, we reshape $O$ so that, for each cluster $X$ in $T$, only a bounded number of pairwise disjoint subtrees can have leaves both in and outside $X$. In \zcref{sec:paths}, we reorder subtrees along paths to obtain the separation bound for all clusters in $T$ simultaneously.

Finally, in \zcref{sec:algorithm}, we use the bound $p(k,2k)=O(k^4)$ to solve the compression step by dynamic programming on $T$, completing the proofs of \zcref{thm:cw,thm:mw}. The dynamic program searches for $U$ together with a \emph{class encoding} that specifies the adjacencies of $G$ on $U$ using $k$ labels. A layout with ordered children and such an encoding corresponds naturally to a \emph{slick $k$-expression} in the sense of F{\"u}rer, Hoppen, Jacobs, and Trevisan~\cite{FHJT}. By \zcref{lem:class-encoding}, a layout admits such an encoding if and only if its width is at most $k$. 

At each node $t$ of $T$, a state records the local choices for $U$ and its encoding, as well as how the pieces of $U$ connect within the subtree rooted at $t$. It also stores reachability relations in auxiliary digraphs to check that the encoding defines $G$.

\section{Preliminaries}\label{sec:definitions}

For a positive integer $n$, let $[n]=\{1,\ldots,n\}$.
Unless otherwise stated, all graphs in this paper are finite, simple, and undirected.
The dynamic program in Section~\ref{sec:algorithm} uses auxiliary directed graphs.

For a graph $G$, we denote by $V(G)$ and $E(G)$ the vertex set and the edge set of $G$, respectively.
For $v\in V(G)$, let $N_G(v)$ denote the set of neighbors of $v$ in $G$, and let $\deg_G(v)=|N_G(v)|$.

For $X\subseteq V(G)$, let $G[X]$ be the subgraph of $G$ induced by $X$, and let $G-X=G[V(G)\setminus X]$.
For $F\subseteq E(G)$, let $G-F$ be the graph obtained from $G$ by deleting all edges in $F$.
For a vertex $v$ and an edge $e$ of $G$, we write $G-v$ and $G-e$ for $G-\{v\}$ and $G-\{e\}$, respectively.

For a directed graph $D$, we denote by $V(D)$ and $A(D)$ its vertex set and arc set, respectively.
We write $u\to v$ for an arc from $u$ to $v$. The \emph{indegree} of a vertex $v$ is the number of arcs entering $v$, and its \emph{outdegree} is the number of arcs leaving $v$.
We say that $D$ is \emph{connected} if its underlying undirected graph is connected.

A \emph{rooted tree} is a tree with a distinguished node called the \emph{root}. In a rooted tree, a node $u$ is an \emph{ancestor} of $v$, and $v$ is a \emph{descendant} of $u$, if $u$ lies on the unique path from the root to $v$, including its endpoints. The ancestor or descendant is \emph{proper} if $u\ne v$. The \emph{lowest common ancestor} of a nonempty set of nodes is their unique common ancestor of greatest distance from the root. A \emph{rooted full binary tree} is a rooted tree in which every node has either zero or two children. A node with no children is a \emph{leaf}, and a node with children is an \emph{internal node}. In particular, the one-node tree is a rooted full binary tree.

\subsection{Clique-width}\label{sec:clique-width}

For an integer $k\ge 1$, a \emph{$k$-labeled graph} is a graph $G$ together with a map from $V(G)$ to $[k]$. A \emph{$k$-expression} is a term built using the following four operations.
\begin{itemize}
\item $i(v)$ creates a graph with a single vertex $v$ of label $i$.
\item $G_1\oplus G_2$ is the disjoint union of two $k$-labeled graphs.
\item $\eta_{i,j}(G)$, for distinct labels $i$ and $j$, adds all edges between vertices of label $i$ and vertices of label $j$.
\item $\rho_{i\to j}(G)$ changes every label $i$ into $j$.
\end{itemize}
A \emph{clique-expression} is a $k$-expression for some $k\ge 1$. It defines the graph obtained by forgetting the labels. The \emph{clique-width} of a graph $G$, denoted by $\cw(G)$, is the smallest $k$ for which some $k$-expression defines $G$.

\subsection{Module-width}\label{sec:module-width}

A \emph{layout} of a graph $G$ is a rooted full binary tree $U$ together with a bijection from the leaves of $U$ to $V(G)$. We identify each leaf with its vertex under this bijection and write $U$ for the layout. For each node $t$ of $U$, let $L_U(t)$ be the set of vertices corresponding to the leaves of the subtree rooted at $t$. We call $L_U(t)$ the \emph{cluster} of $t$ in $U$. The cluster of the root is $V(G)$, and the cluster of a leaf consists of its own vertex. Every cluster is nonempty. A cluster is \emph{proper} if it is different from $V(G)$. A family of sets is \emph{laminar} if any two of its members are disjoint or one contains the other. The clusters of a layout form a laminar family.

Let $W$ be a nonempty set of leaves of $U$. The \emph{restriction} of $U$ to $W$ is the tree obtained by taking the union of the paths from the root to the leaves in $W$ and suppressing every node with just one child. We suppress a non-root node with one child by replacing its two incident edges with an edge from its parent to its child. We suppress a root with one child by making that child the new root. The resulting tree has leaf set $W$, and its clusters are precisely the nonempty intersections $L\cap W$ as $L$ ranges over the clusters of $U$.

\begin{figure}[t]
\centering
\begin{tikzpicture}[v/.style={circle,draw,inner sep=0pt,minimum size=12pt,font=\small},
  lf/.style={font=\small,inner sep=1.5pt}]
\begin{scope}
\node[v] (g0) at (0,0) {0};
\node[v] (g1) at (1.05,0.8) {1};
\node[v] (g2) at (-1.05,0.8) {2};
\node[v] (g3) at (-1.05,-0.8) {3};
\node[v] (g5) at (1.05,-0.8) {5};
\node[v] (g4) at (2.0,0) {4};
\draw (g0)--(g1) (g0)--(g2) (g0)--(g3) (g0)--(g5) (g1)--(g5);
\node at (0.45,-1.75) {(a)};
\end{scope}
\begin{scope}[xshift=6.2cm,yshift=1.15cm]
\node[inode] (r) at (0,0) {};
\node[inode] (u) at (-1.1,-0.75) {};
\node[inode] (v) at (1.1,-0.75) {};
\node[inode] (a) at (-1.65,-1.5) {};
\node[inode] (b) at (-0.55,-1.5) {};
\node[lf] (l0) at (-1.95,-2.3) {0};
\node[lf] (l1) at (-1.35,-2.3) {1};
\node[lf] (l2) at (-0.85,-2.3) {2};
\node[lf] (l3) at (-0.25,-2.3) {3};
\node[lf] (l4) at (0.8,-1.55) {4};
\node[lf] (l5) at (1.4,-1.55) {5};
\draw (r)--(u) (r)--(v) (u)--(a) (u)--(b) (a)--(l0) (a)--(l1) (b)--(l2) (b)--(l3) (v)--(l4) (v)--(l5);
\node[font=\scriptsize,above=1pt] at (r) {$q=1$};
\node[font=\scriptsize,left=2pt] at (u) {$q=2$};
\node[font=\scriptsize,right=2pt] at (v) {$q=2$};
\node[font=\scriptsize,left=2pt] at (a) {$q=2$};
\node[font=\scriptsize,right=1pt] at (b) {$q=1$};
\node at (0,-2.9) {(b)};
\end{scope}
\end{tikzpicture}
\caption{(a) A graph on six vertices. (b) A layout of this graph. Each internal node with cluster $S$ is labeled with its $S$-out complexity $q(S)$, and every leaf contributes one. The largest value is two, so the layout has width two.}
\label{fig:definitions}
\end{figure}
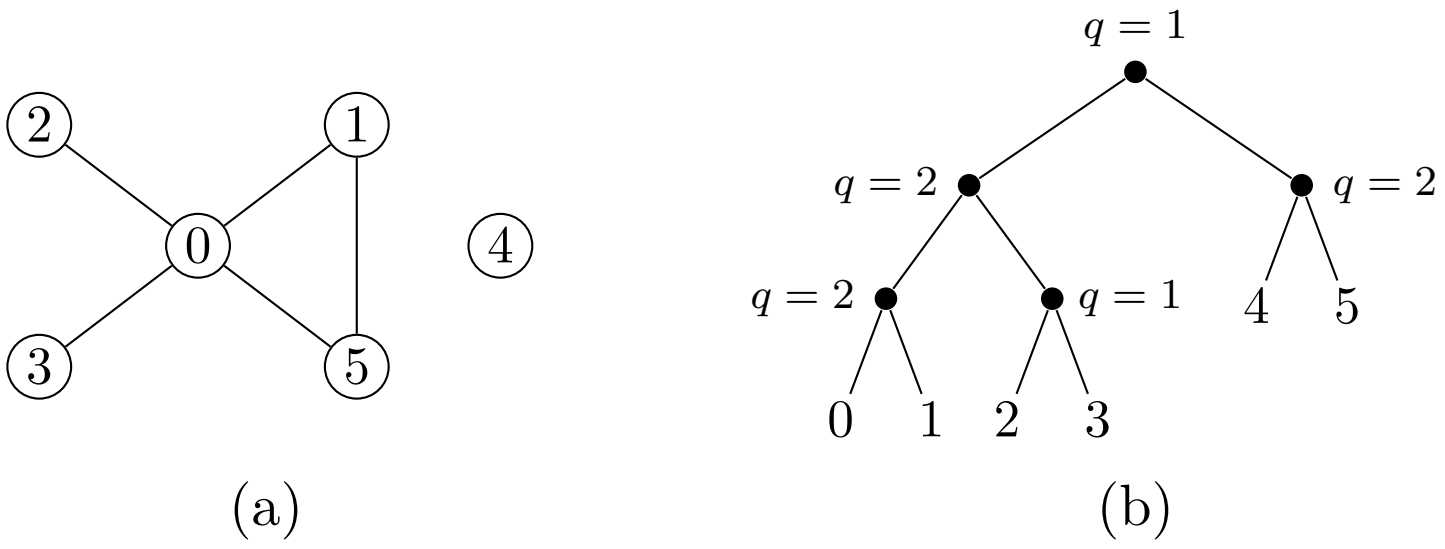

For $S\subseteq V(G)$ and $x\in S$, the \emph{$S$-external neighborhood} of $x$ is the set $N_G(x)\setminus S$. The \emph{$S$-out complexity} is the number of distinct $S$-external neighborhoods of vertices in $S$,
\[
 q_G(S)=|\{N_G(x)\setminus S:x\in S\}|,
\]
and we write $q(S)$ when $G$ is clear from the context. The \emph{width} of a layout $U$, denoted by $\wdt(U)$, is the maximum out complexity over its clusters, that is, $\max_{t\in V(U)}q_G(L_U(t))$. The \emph{module-width} of a graph $G$, denoted by $\mw(G)$, is the minimum width of a layout of $G$.
\zcref{fig:definitions} shows a layout of width two.

In a clique-expression, later operations treat vertices with the same label identically. Conversely, vertices of a cluster $S$ with the same $S$-external neighborhood can share a label when the rest of the graph is assembled. Rao made this relationship precise.
We include the proof to give an explicit bound on the time needed to convert a layout into a clique-expression.

\begin{proposition}[note={Rao~\cite{Rao}}]\label{prop:rao}
Every graph $G$ satisfies $\mw(G)\le\cw(G)\le 2\mw(G)$. Moreover, given an $n$-vertex graph $G$ and a layout of $G$ of width at most $k$, one can construct a $2k$-expression for $G$ in $O(k^2n^2)$ time.
\end{proposition}
\begin{proof}
We recall the standard arguments and first consider a $k$-expression defining $G$. After unary operations are suppressed, its disjoint-union operations form a rooted full binary tree whose leaves correspond to the vertex creations, that is, a layout of $G$. At each disjoint-union node, all later operations treat vertices with the same label identically, so such vertices acquire the same neighbors outside the corresponding subexpression. Hence $q(S)\le k$ for every cluster $S$, and $\mw(G)\le\cw(G)$.

Conversely, let $U$ be a layout of $G$ of width at most $k$. We process $U$ from the leaves upwards. At each node $t$ with cluster $S=L_U(t)$, we construct a $2k$-expression for $G[S]$ whose final labels lie in $[k]$. Two vertices receive the same final label exactly when they have the same $S$-external neighborhood. We keep one representative vertex of each label class. At a leaf, we create its vertex with label~$1$.

At an internal node $t$, we apply $\rho_{i\to i+k}$ for each $i\in[k]$ to the expression for one child. The two children now use disjoint sets of labels. We take the disjoint union and, for each pair of labels $i,j$ from different children, apply $\eta_{i,j}$ if their representatives are adjacent in $G$. This adds exactly the edges between the two child clusters, since all vertices in each class have the same neighbors outside their child cluster.

Each child class is contained in a single class at $t$, since passing to $t$ only restricts the external neighborhoods to $V(G)\setminus S$. We group the child classes by the $S$-external neighborhoods of their representatives. In each group we keep one label and change all other labels to it. Since at most $k$ labels remain, we can replace those greater than $k$ by distinct unused labels in $[k]$. This completes the construction and proves $\cw(G)\le 2\mw(G)$.

We store the adjacency matrix of $G$. At each internal node $t$, we mark the vertices of $S$ in $O(n)$ time by traversing the subtree rooted at $t$. We collect the at most $2k$ representatives from both children and compare their adjacency rows pairwise on the unmarked columns. This takes $O(k^2n)$ time per node. Each node adds $O(k^2)$ operations to the expression. Since $U$ has $2n-1$ nodes, the total running time is $O(k^2n^2)$.
If the label classes, the maps between them, and the adjacency tables are already given, the construction takes only $O(k^2n)$ time.
\end{proof}

A \emph{cut} of $G$ is a pair $(A,B)$ of disjoint subsets of $V(G)$ with $A\cup B=V(G)$. For $X\subseteq V(G)$ we use the cut $(X,V(G)\setminus X)$, allowing one side to be empty. In a layout $U$, a node $t$ is \emph{$X$-mixed} if its cluster meets both $X$ and $V(G)\setminus X$, and \emph{monochromatic} if its cluster is contained in one of these two sets. A \emph{minimal mixed node} is a mixed node whose two children are monochromatic. Since the node is mixed, its children have opposite colors. We write $h_U(X)$ for the number of minimal $X$-mixed nodes of $U$. Exchanging $X$ and $V(G)\setminus X$ preserves which clusters meet both sides, so the mixed nodes and hence the minimal mixed nodes are the same. In particular, $h_U(X)=h_U(V(G)\setminus X)$. 

The \emph{separation cost} $\lambda_U(X)$ is the minimum size of a set $D\subseteq E(U)$ such that no component of $U-D$ contains both a leaf in $X$ and a leaf in $V(G)\setminus X$. These two quantities depend only on how the labeled leaves are arranged in $U$, whereas $q_G(X)$ depends only on $G$ and $X$. For the layout of \zcref{fig:definitions}(b) and $X=\{0,2,4\}$, the three nodes directly above the leaves are minimal mixed nodes, so $h_U(X)=\lambda_U(X)=3$. In the same tree, $\lambda_U(\{0,1,2,3\})=1$ because $\{0,1,2,3\}$ is a cluster. Two cuts are \emph{compatible} if one of the four sets obtained by intersecting a side of the first cut with a side of the second cut is empty. We call sets $X,Y\subseteq V(G)$ compatible if the cuts they define are compatible. Since the clusters of $T$ are laminar, any two cuts defined by clusters of $T$ are compatible. 

\subsection{Matrices}\label{sec:matrices}

All matrix and vector operations are over the binary field $\mathbb F_2$. For a finite set $C$, the vector space $\mathbb F_2^C$ consists of all functions $C\to\mathbb F_2$, with pointwise addition and scalar multiplication. We write $z_c$ for the value of $z$ at $c$. For $z\in\mathbb F_2^C$ and $X\subseteq C$, its \emph{support} is $\operatorname{supp}(z)=\{c\in C:z_c=1\}$, and its \emph{restriction} to $X$ is the vector $z|_X\in\mathbb F_2^X$ with $(z|_X)_c=z_c$ for every $c\in X$. In particular, $\operatorname{supp}(u-v)$ consists of the coordinates on which $u$ and $v$ differ.

Let $M$ be a matrix with rows indexed by $A$ and columns indexed by $B$. Its \emph{row space} $\operatorname{row}(M)\subseteq\mathbb F_2^B$ is the span of its rows, and its \emph{column space} $\operatorname{col}(M)\subseteq\mathbb F_2^A$ is the span of its columns. 

\begin{lemma}\label{lem:matrix-bases}
Let $M$ be a matrix with $s=\operatorname{rank}(M)$. If $M$ has $h$ distinct rows, then $s\le h\le 2^s$. 
\end{lemma}
\begin{proof}
The distinct rows span the row space, so they contain a basis of size $s$. The space has $2^s$ elements, giving the upper bound on $h$. 
\end{proof}

For a cut $(A,B)$ of $G$, its \emph{cut matrix} is the binary matrix $M$ with rows indexed by $A$ and columns indexed by $B$, where $M_{ab}=1$ if and only if $ab\in E(G)$. The \emph{cut rank} of $A$ in $G$ is the rank of $M$ over $\mathbb F_2$. The support of the row indexed by $a\in A$ is its $A$-external neighborhood $N_G(a)\cap B$. Thus $M$ has $q(A)$ distinct rows, and $\operatorname{rank}(M)\le q(A)\le 2^{\operatorname{rank}(M)}$ by \zcref{lem:matrix-bases}. 

We fix a subspace $W\subseteq\mathbb F_2^C$. For $D\subseteq C$, the coordinate restriction $\operatorname{res}_D$ sends $z\in W$ to $z|_D\in\mathbb F_2^D$. Its kernel is
$\ker\operatorname{res}_D=\{z\in W:z_c=0\text{ for every }c\in D\}$.

\begin{lemma}\label{lem:matrix-kernels}
Let $C$ be a finite set and let $W$ be a subspace of $\mathbb F_2^C$.
For any $D\subseteq C$, two vectors $u,v\in W$ have the same set of nonzero coordinates in $D$ if and only if $u-v\in\ker\operatorname{res}_D$. If $D\subseteq E\subseteq C$, then $\ker\operatorname{res}_E\subseteq\ker\operatorname{res}_D$, with equality whenever the two kernels have the same dimension. If $X,Y\subseteq C$ are disjoint, then
\[
 \dim\ker\operatorname{res}_{C\setminus X}+\dim\ker\operatorname{res}_{C\setminus Y}
 \le \dim\ker\operatorname{res}_{C\setminus(X\cup Y)}.
\]
\end{lemma}
\begin{proof}
Over $\mathbb F_2$, the nonzero coordinates of $u$ and $v$ in $D$ are the same exactly when $u_c=v_c$ for every $c\in D$, or equivalently when $(u-v)|_D=0$. A vector that vanishes on $E$ also vanishes on $D\subseteq E$, and a proper inclusion of finite-dimensional spaces strictly increases dimension. For disjoint $X$ and $Y$, only the zero vector can be supported on both. The subspaces of vectors supported on $X$ and on $Y$ therefore have a direct sum, and every vector in that sum is supported on $X\cup Y$. This gives the inequality.
\end{proof}

\section{Counting external neighborhoods across a two-color cut}\label{sec:rectangle}

When we rearrange a layout of width at most $k$, each new cluster $S$ must still satisfy $q(S)\le k$, where $q(S)$ counts the distinct neighborhoods $N_G(v)\setminus S$ among vertices $v\in S$. We consider a fixed partition $(A,B)$ of the vertex set and two sets $D\subseteq E$ with $q(D),q(E)\le k$. We want to grow $D$ into $E$ in two steps, adding the vertices of $E\setminus D$ on one side of the cut first and those on the other side second. Can we choose the order so that the intermediate set also has out complexity at most $k$?

We associate with each vertex set an ordered pair of integers called its \emph{record} for the fixed cut. If $D$ and $E$ have the same record, then for every $D\subseteq S\subseteq E$, \zcref{lem:rectangle} expresses $q(S)$ as the sum of two counts, one depending only on $S\cap A$ and the other only on $S\cap B$, minus a constant for the neighborhoods counted twice. It follows that at least one of the two orders keeps the intermediate set within the bound $k$ (\zcref{cor:serialize}). We also bound how often the record can change along the paths used to rearrange the layout (\zcref{lem:aggregate}).

Let $(A,B)$ be a cut of a graph $G$, and let $M$ be its cut matrix with rows in $A$ and columns in $B$. We write $s=\operatorname{rank}(M)$ for the cut rank of $A$.
We fix a side $C\in\{A,B\}$, and choose a set $Y$ of vertices on the opposite side. The \emph{odd neighborhood of $Y$ on $C$} is the set of vertices of $C$ with an odd number of neighbors in $Y$, 
\[
 \operatorname{Odd}_C(Y)=\{v\in C:|N_G(v)\cap Y|\text{ is odd}\}.
\]
For $S\subseteq V(G)$, let $K_C(S)$ consist of those odd neighborhoods that lie entirely in $S$,
\[
 K_C(S)=\{\operatorname{Odd}_C(Y):Y\subseteq V(G)\setminus C,\ \operatorname{Odd}_C(Y)\subseteq S\}.
\]

We identify each subset of $C$ with its indicator vector. The vector of $\operatorname{Odd}_C(Y)$ is the sum over $\mathbb F_2$ of the vectors of $N_G(y)\cap C$ for $y\in Y$. The summands are the columns of $M$ indexed by $Y$ when $C=A$, and the rows indexed by $Y$ when $C=B$. The odd neighborhood lies in $S$ precisely when its vector vanishes on $C\setminus S$. Hence
\[
 \begin{aligned}
 K_A(S)&=\{z\in\operatorname{col}(M):z_a=0\text{ for every }a\in A\setminus S\},\\
 K_B(S)&=\{z\in\operatorname{row}(M):z_b=0\text{ for every }b\in B\setminus S\}.
 \end{aligned}
\]
For the cut $(A,B)$, we define an ordered pair $(f,d)$ of \emph{record functions} on the subsets of $V(G)$. The first record function is given by $f(S)=\dim K_A(S)+\dim K_B(S)$. By \zcref{lem:matrix-kernels}, $f$ is nondecreasing, with $f(\varnothing)=0$ and $f(V(G))=2s$. Applying the disjoint-set inequality of that lemma on each side of the cut gives, for disjoint $S_1,S_2$,
\begin{equation}\label{eq:rank-charge}
 f(S_1)+f(S_2)\le f(S_1\cup S_2).
\end{equation}
The second record function is given by
\[
 d(S)=\bigl|\{N_G(a)\setminus S:a\in S\cap A\}
            \cap\{N_G(b)\setminus S:b\in S\cap B\}\bigr|.
\]
Thus each external neighborhood counted by $d(S)$ has a witness in $S\cap A$ and a witness in $S\cap B$. The \emph{record} of $S$ for the fixed cut $(A,B)$ is the ordered pair $(f(S),d(S))$.

We view the two indices in the following lemma as coordinates on a grid. Moving right advances along the chain on side $A$ and keeps the chosen set on side $B$ fixed. Moving up advances along the chain on side $B$ and keeps the chosen set on side $A$ fixed.

\begin{lemma}\label{lem:rectangle}
Let $(A,B)$ be a cut of a graph $G$, and let $(f,d)$ be the ordered pair of record functions for this cut. Let
$A_0\subseteq\cdots\subseteq A_a\subseteq A$ and $B_0\subseteq\cdots\subseteq B_b\subseteq B$ be two chains.
For $0\le i\le a$ and $0\le j\le b$, let $S_{ij}=A_i\cup B_j$.
Suppose that $f(S_{00})=f(S_{ab})$.
\begin{enumerate}
\item\label{item:rectangle-independence} We partition $A_i$ and $B_j$ separately by equality of $S_{ij}$-external neighborhoods. For fixed $i$, the partition of $A_i$, and hence its number of classes $r_A(i)$, is independent of $j$. Likewise, for fixed $j$, the partition of $B_j$, and hence its number of classes $r_B(j)$, is independent of $i$.
\item\label{item:rectangle-additivity} The number $d(S_{ij})$ is nondecreasing in each index. If we also have $d(S_{00})=d(S_{ab})=d$, then for every pair $(i,j)$ we have $d(S_{ij})=d$ and
$q(S_{ij})=r_A(i)+r_B(j)-d$.
\end{enumerate}
\end{lemma}
\begin{proof}
For every pair $(i,j)$, we have $S_{00}\subseteq S_{ij}\subseteq S_{ab}$. Hence \zcref{lem:matrix-kernels} gives
\[
\begin{aligned}
 K_A(S_{00}) &\subseteq K_A(S_{ij}) \subseteq K_A(S_{ab}),\\
 K_B(S_{00}) &\subseteq K_B(S_{ij}) \subseteq K_B(S_{ab}).
\end{aligned}
\]
A strict inclusion in either line would give $f(S_{00})<f(S_{ab})$, since $f(S)=\dim K_A(S)+\dim K_B(S)$. Thus all four inclusions are equalities.

We fix $i$ and distinct vertices $x,x'\in A_i$. Let $D=\operatorname{Odd}_B(\{x,x'\})$, the set of vertices in $B$ adjacent to exactly one of them. The two vertices have the same neighbors in $B\setminus B_j$ exactly when $D\subseteq B_j$, or equivalently, $D\in K_B(S_{ij})$. Applying the equalities above at $(i,j)$ and $(i,0)$ gives $K_B(S_{ij})=K_B(S_{i0})$. Thus $x$ and $x'$ have the same neighbors in $B\setminus B_j$ if and only if they have the same neighbors in $B\setminus B_0$. The other part of $V(G)\setminus S_{ij}$ is $A\setminus A_i$, which is fixed. Hence the partition of $A_i$ is the same for every $0\le j\le b$. For fixed $j$, the same argument using $K_A(S_{ij})=K_A(S_{0j})$ shows that the partition of $B_j$ is independent of $i$.

We now show that $d(S_{ij})$ is nondecreasing in $j$. We fix $i$, choose $0\le j\le j'\le b$, and write $S=S_{ij}$ and $S'=S_{i j'}$. We construct an injection from the external neighborhoods counted by $d(S)$ to those counted by $d(S')$. For each such neighborhood $Y$ at $S$, there are vertices $x\in A_i$ and $y\in B_j$ with $N_G(x)\setminus S=N_G(y)\setminus S=Y$. Both vertices belong to $S'$, and
\[
 N_G(x)\setminus S'=N_G(y)\setminus S'=Y\setminus S'.
\]
Thus $Y\mapsto Y\setminus S'$ sends each neighborhood counted by $d(S)$ to one counted by $d(S')$.

We prove injectivity by considering two distinct neighborhoods $Y_1,Y_2$ counted by $d(S)$. We choose $x_1,x_2\in A_i$ with $N_G(x_1)\setminus S=Y_1$ and $N_G(x_2)\setminus S=Y_2$. Since $Y_1\ne Y_2$, the vertices $x_1,x_2$ lie in different classes of the partition of $A_i$. By part~(\ref{item:rectangle-independence}), this partition is unchanged when $j$ increases to $j'$. Thus $Y_1\setminus S'\ne Y_2\setminus S'$, proving injectivity and hence $d(S_{ij})\le d(S_{i j'})$. When $j$ is fixed and $i$ increases, the same proof uses the partition of $B_j$. Hence $d(S_{ij})$ is nondecreasing in each index.

It follows that $d(S_{00})\le d(S_{ij})\le d(S_{ab})$ for every pair $(i,j)$. If $d(S_{00})=d(S_{ab})=d$, then $d(S_{ij})=d$ for all $i,j$. The two sides contribute $r_A(i)$ and $r_B(j)$ distinct external neighborhoods, respectively, and exactly $d$ neighborhoods occur on both sides. Their union therefore has size $q(S_{ij})=r_A(i)+r_B(j)-d$.
\end{proof}

\begin{corollary}\label{cor:serialize}
If $D,F\subseteq V(G)$ are disjoint sets with $q(D)\le k$ and $q(D\cup F)\le k$, and $D$ and $D\cup F$ have the same record for the cut $(A,B)$, then at least one of the sets $D\cup(F\cap A)$ and $D\cup(F\cap B)$ has out complexity at most $k$.
\end{corollary}
\begin{proof}
We apply \zcref{lem:rectangle} with $A_0=D\cap A$, $A_1=(D\cup F)\cap A$, $B_0=D\cap B$, and $B_1=(D\cup F)\cap B$. Since $D$ and $D\cup F$ have the same record, part~(\ref{item:rectangle-additivity}) gives the following four counts with $d=d(D)=d(D\cup F)$.
\[
\begin{aligned}
 q(D)            &=r_A(0)+r_B(0)-d,\\
 q(D\cup(F\cap A))&=r_A(1)+r_B(0)-d,\\
 q(D\cup(F\cap B))&=r_A(0)+r_B(1)-d,\\
 q(D\cup F)      &=r_A(1)+r_B(1)-d.
\end{aligned}
\]
Adding the two middle expressions gives the same sum as adding the first and the last. Hence
\[
 q(D\cup(F\cap A))+q(D\cup(F\cap B))=q(D)+q(D\cup F)\le 2k.
\]
Thus, at least one of $D\cup(F\cap A)$ and $D\cup(F\cap B)$ has out complexity at most $k$.
\end{proof}

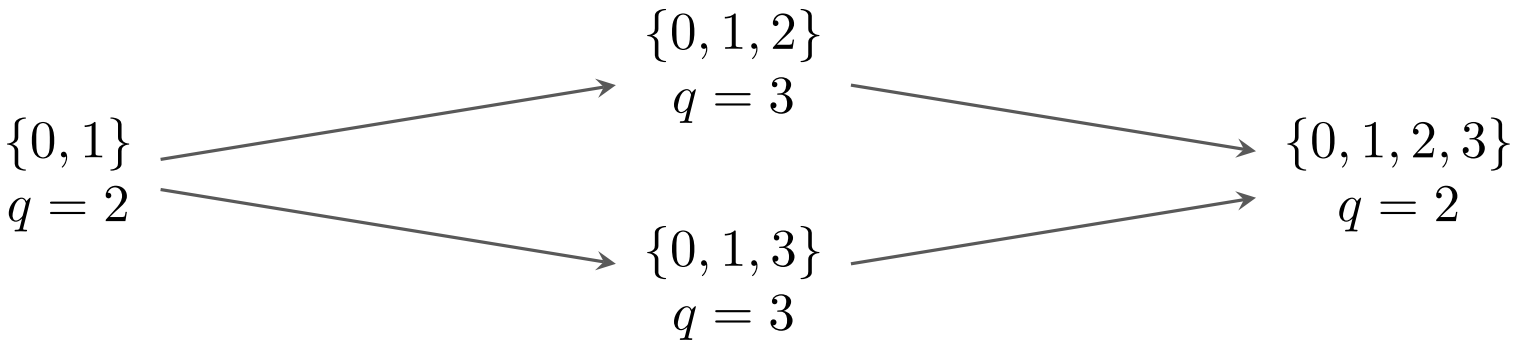
\begin{figure}[t]
\centering
\begin{tikzpicture}[x=1cm,y=0.92cm,>=stealth,
    arr/.style={->,draw=black!65,semithick,shorten >=2pt,shorten <=2pt},
    lab/.style={align=center,inner sep=3pt,font=\small}]
\node[lab] (start) at (-4.4,0) {$\{0,1\}$\\$q=2$};
\node[lab] (upper) at (0,0.78) {$\{0,1,2\}$\\$q=3$};
\node[lab] (lower) at (0,-0.78) {$\{0,1,3\}$\\$q=3$};
\node[lab] (finish) at (4.4,0) {$\{0,1,2,3\}$\\$q=2$};
\draw[arr] (start) -- (upper);
\draw[arr] (start) -- (lower);
\draw[arr] (upper) -- (finish);
\draw[arr] (lower) -- (finish);
\end{tikzpicture}
\caption{Attaching the vertices $2$ and $3$ to the cluster $\{0,1\}$ of \zcref{fig:definitions} one at a time. Each arrow adds one vertex. The out complexity is two at both endpoints and three at each intermediate set. In such a situation the construction of \zcref{sec:mixed-minima} attaches the subtree on $\{2,3\}$ as a whole.}
\label{fig:exception}
\end{figure}

We now show that the hypothesis on the records in \zcref{cor:serialize} cannot be dropped. We return to the graph of \zcref{fig:definitions}, with $A=\{0,2,4\}$ and $B=\{1,3,5\}$. The sets $D=\{0,1\}$ and $D\cup F=\{0,1,2,3\}$ satisfy $q(D)=q(D\cup F)=2$, but attaching $F=\{2,3\}$ one vertex at a time passes through one of the two middle sets in \zcref{fig:exception}, and both have out complexity three. By \zcref{cor:serialize}, the records of $D$ and $D\cup F$ must differ. 

Let $U$ be a layout of $G$ of width at most $k$, and write $S_v=L_U(v)$ for the cluster of a node $v$. At $v$, the value $d(S_v)$ counts the distinct sets $Y$ for which some $a\in S_v\cap A$ and $b\in S_v\cap B$ have the same external neighborhood $N_G(a)\setminus S_v=N_G(b)\setminus S_v=Y$. Since $q(S_v)$ counts all distinct $S_v$-external neighborhoods, we have
\[
 0\le d(S_v)\le q(S_v)\le k \qquad\text{at every node $v$ of $U$.}
\]
Along a path from a node to one of its ancestors, the clusters grow by inclusion. By \zcref{lem:rectangle}(\ref{item:rectangle-additivity}), $d(S_v)$ is nondecreasing along any subpath on which $f(S_v)$ is constant. Its values are integers between $0$ and $k$, so it increases strictly at most $k$ times on that subpath. We shall use~\eqref{eq:rank-charge} to count the changes of $f$ over all paths used for the fixed cut.

\begin{lemma}\label{lem:aggregate}
For integers $k\ge 1$ and $r,t\ge 0$, let $\recordbound(k,r,t)=2r+k(t+2r)$.
Let $(A,B)$ be a cut of a graph $G$, and let $s$ be the cut rank of $A$. Let $U$ be a layout of $G$ of width at most $k$. We write $S_v=L_U(v)$ for each node $v$ of $U$ and consider the record $(f(S_v),d(S_v))$ of this cluster for $(A,B)$.

Let $P_1,\ldots,P_t$ be edge-disjoint paths in $U$, and let $F=\bigcup_{i=1}^t E(P_i)$. Suppose that whenever $vc\in F$, where $c$ is a child of $v$ and $c'$ is its sibling, we have $vc'\notin F$ and the subtree rooted at $c'$ contains no edge of $F$. Then at most $2s$ edges $vc\in F$ with parent $v$ and child $c$ satisfy $f(S_c)<f(S_v)$. The records at the endpoints differ on at most $\recordbound(k,s,t)$ edges of $F$. In particular, if $s\le r$, the number of such edges is at most $\recordbound(k,r,t)$.
\end{lemma}
\begin{proof}
We associate with each node $v$ the sum of $f(S_u)-f(S_c)$ over the edges $uc\in F$ in the subtree rooted at $v$, where $u$ is the parent of $c$. We prove by induction that this sum is at most $f(S_v)$. It is zero at a leaf. If neither child edge of $v$ belongs to $F$, the two sums for the children add to at most $f(S_v)$ by~\eqref{eq:rank-charge}. If $vc\in F$ for a child $c$ of $v$, the other child's subtree contributes zero. The sum is then at most $f(S_c)+f(S_v)-f(S_c)=f(S_v)$. At the root this gives $f(V(G))=2s$. 

Each strictly positive increment is an integer, so there are at most $2s$ of them. Since no node has two child edges in $F$, each path can be traversed from child to parent throughout. We delete from each $P_i$ the edges on which $f$ increases. This leaves at most $t+2s$ subpaths in total, on each of which $f(S_v)$ is constant. By \zcref{lem:rectangle}(\ref{item:rectangle-additivity}), $d(S_v)$ is nondecreasing along each such subpath. Since $d(S_v)$ is an integer and $0\le d(S_v)\le q(S_v)\le k$, it increases strictly at most $k$ times per subpath. Thus the record changes on at most $2s+k(t+2s)=\recordbound(k,s,t)$ edges of $F$.
\end{proof}

\section{Bounding the number of minimal mixed nodes}\label{sec:mixed-minima}

We fix a graph $G$ and a set $X\subseteq V(G)$. We reshape a layout of width at most $k$ to bound the number of minimal $X$-mixed nodes in terms of $k$ and the cut rank of $X$. If the leaf set $F$ of a subtree meets both sides of the cut, we can join its restrictions to $F\cap X$ and $F\setminus X$ under a new root. Only this root is $X$-mixed in the resulting subtree. Two things can go wrong. The restrictions might contain a cluster of out complexity greater than $k$. Attaching the two restrictions to the rest of the tree one after the other might also produce such an intermediate set. We handle the first problem by marking leaves that index a row basis and a column basis of the cut matrix. In a subtree avoiding these leaves, each basis still lies outside. The second problem is handled by \zcref{cor:serialize}. The transformation never increases the number of minimal mixed nodes for any compatible cut. In \zcref{cor:all-minima}, we use this property to treat the clusters of the input layout one after another.

\begin{lemma}\label{lem:stageone}
Let $k\ge 1$ and $r\ge 0$ be integers.
Let $O$ be a layout of a graph $G$ of width at most $k$, and let $X\subseteq V(G)$ with cut rank at most $r$. Then there is a layout $O'$ of $G$ of width at most $k$ such that
\begin{itemize}
\item $h_{O'}(X)\le 14r+6+k(10r+4)$, and
\item $h_{O'}(Y)\le h_O(Y)$ for every $Y\subseteq V(G)$ compatible with $X$.
\end{itemize}
\end{lemma}
\begin{proof}
We set $m_0=4r+2$ and $h_0=3m_0+\recordbound(k,r,2m_0)$, where $\recordbound(k,r,t)=2r+k(t+2r)$ is the bound from \zcref{lem:aggregate}.
If $X=\varnothing$ or $X=V(G)$, then $h_O(X)=0$ and we take $O'=O$. Otherwise, we set $A=X$ and $B=V(G)\setminus X$ and let $M$ be the cut matrix of $(A,B)$. We choose $Z_A\subseteq A$ and $Z_B\subseteq B$ indexing a row basis and a column basis of $M$, respectively. Both sets have size $s=\operatorname{rank}(M)\le r$.

We initially mark the root of $O$ and, for each vertex $v\in Z_A\cup Z_B$, the unique leaf of $O$ labeled by $v$. Let $t_0$ be the number of these initial marks, so $t_0\le 2s+1$. We then mark the lowest common ancestor of each pair of marked nodes, repeating this step until no new marks are added. Let $m$ be the final number of marked nodes. Each additional mark is one of the at most $t_0-1$ branching nodes of the subtree spanned by the initial marks, so $m\le 2t_0-1\le m_0$.

Let $u$ be a marked internal node of $O$, and let $c$ be one of its children, as in \zcref{fig:stageone}(a). If the subtree rooted at $c$ contains no mark, we call it a \emph{side subtree}. We now consider the case where the subtree contains a mark and descend from $c$ to the first marked node. At each unmarked node on this descent, exactly one child subtree contains a mark, since marks in both child subtrees would make their lowest common ancestor the current node, which would also be marked. The other child subtree is a side subtree.

We list the nodes of this path from bottom to top as $v_0,\ldots,v_t=c$, where $v_0$ is the marked node reached by the descent. If $c$ is marked, then $v_0=c$ and $t=0$. We write $D_i=L_O(v_i)$ for the cluster of $v_i$. For $1\le i\le t$, let $F_i$ be the leaf set of the side subtree at $v_i$, so $D_i=D_{i-1}\cup F_i$.

\begin{claim}\label{clm:restrict-shoot}
Let $w$ be a node of any side subtree and let $W=L_O(w)$. Then
$q(W\cap A)\le q(W)$ and $q(W\cap B)\le q(W)$.
\end{claim}
\begin{clproof}
Since the side subtree contains no marked leaf, both $Z_A$ and $Z_B$ are disjoint from $W$. Thus two vertices of $W\cap A$ with the same $W$-external neighborhood have the same neighbors in $Z_B$. Since every column of $M$ is a linear combination of the columns indexed by $Z_B$, the two corresponding rows of $M$ are equal. In particular, the vertices have the same neighbors in $W\cap B$, so they have the same $(W\cap A)$-external neighborhood. Hence $q(W\cap A)\le q(W)$. The same argument using $Z_A$ proves the second inequality.
\end{clproof}

Let $F$ be the leaf set of a side subtree. For $C\in\{A,B\}$, we define $F|C$ only when $F\cap C\ne\varnothing$, in which case it denotes the restriction of the side subtree to the leaves in $F\cap C$. Each cluster of $F|C$ has the form $W\cap C$ for some cluster $W$ of the side subtree. By \zcref{clm:restrict-shoot}, we have $q(W\cap C)\le q(W)\le k$. Joining the two nonempty restrictions under a new parent produces the original cluster $F$, for which $q(F)\le k$.

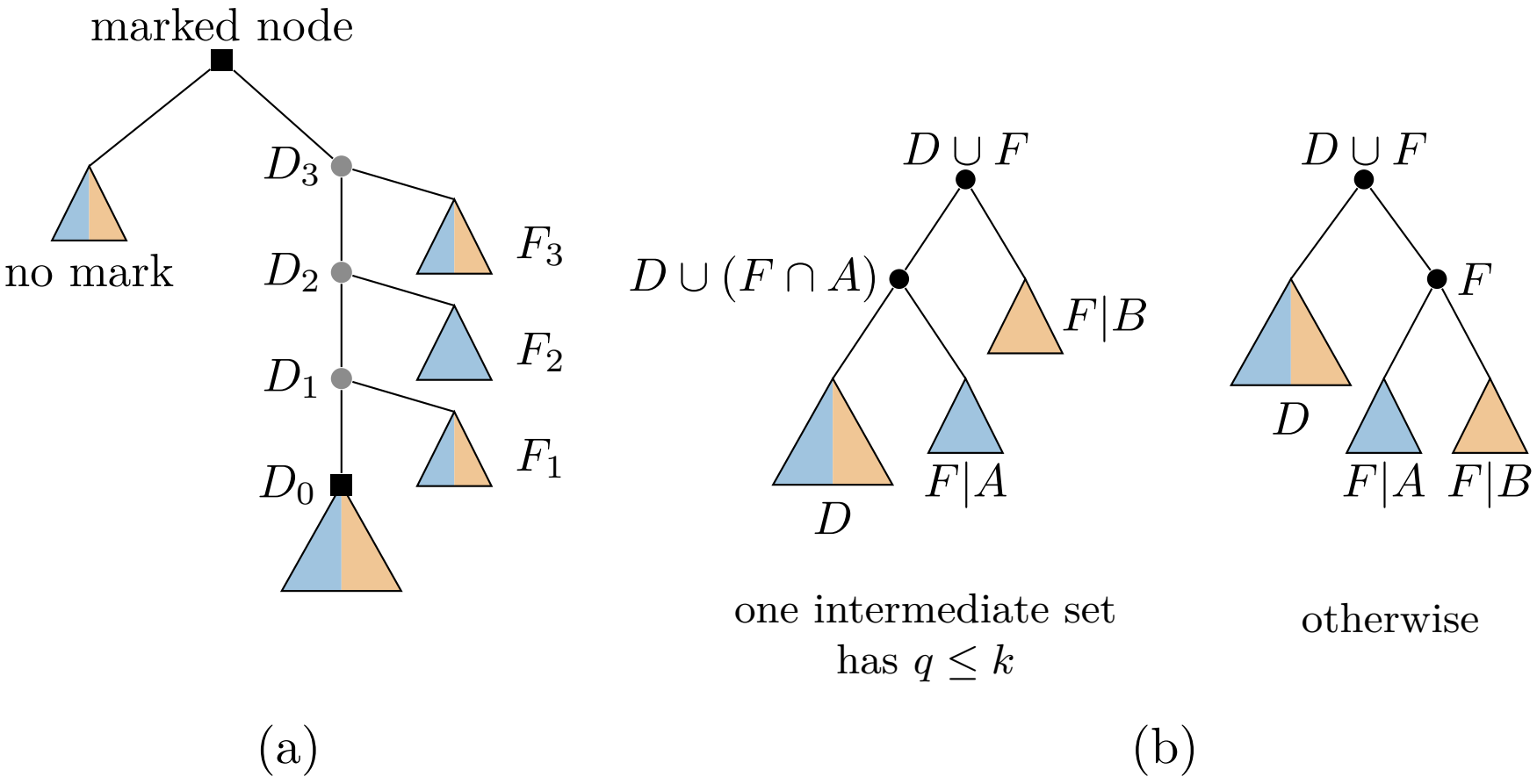
\begin{figure}[t]
\centering
\begin{tikzpicture}[lab/.style={font=\small,inner sep=1pt}]
\begin{scope}
\node[mk] (u) at (0,0) {};
\node[pn] (z3) at (0.9,-0.8) {};
\node[pn] (z2) at (0.9,-1.6) {};
\node[pn] (z1) at (0.9,-2.4) {};
\bigtriM{0.9}{-3.2}
\node[mk] (v) at (0.9,-3.2) {};
\draw (u) -- (-1.0,-0.8);
\triM{-1.0}{-0.8}
\node[lab,below] at (-1.0,-1.42) {no mark};
\draw (u)--(z3)--(z2)--(z1)--(v);
\draw (z3) -- (1.75,-1.05); \triM{1.75}{-1.05}
\draw (z2) -- (1.75,-1.85); \triA{1.75}{-1.85}
\draw (z1) -- (1.75,-2.65); \triM{1.75}{-2.65}
\node[lab] at (2.4,-1.4) {$F_3$};
\node[lab] at (2.4,-2.2) {$F_2$};
\node[lab] at (2.4,-3.0) {$F_1$};
\node[lab,left=3pt] at (z3) {$D_3$};
\node[lab,left=3pt] at (z2) {$D_2$};
\node[lab,left=3pt] at (z1) {$D_1$};
\node[lab,left=4pt] at (v) {$D_0$};
\node[lab,above=3pt] at (u) {marked node};
\node at (0.5,-5.2) {(a)};
\end{scope}
\begin{scope}[xshift=5.6cm,yshift=-0.9cm]
\node[inode] (n2) at (0,0) {};
\node[inode] (n1) at (-0.5,-0.75) {};
\draw (n2)--(n1) (n2)--(0.45,-0.75) (n1)--(-1.0,-1.5) (n1)--(0,-1.5);
\triB{0.45}{-0.75}
\bigtriM{-1.0}{-1.5}
\triA{0}{-1.5}
\node[lab,above=2pt] at (n2) {$D\cup F$};
\node[lab,left=3pt] at (n1) {$D\cup(F\cap A)$};
\node[lab] at (1.05,-1.05) {$F|B$};
\node[lab] at (0,-2.3) {$F|A$};
\node[lab] at (-1.0,-2.55) {$D$};
\node[font=\footnotesize,align=center] at (-0.3,-3.45) {one intermediate set\\has $q\le k$};
\end{scope}
\begin{scope}[xshift=8.6cm,yshift=-0.9cm]
\node[inode] (n) at (0,0) {};
\node[inode] (m) at (0.55,-0.75) {};
\draw (n)--(-0.55,-0.75) (n)--(m) (m)--(0.15,-1.5) (m)--(0.95,-1.5);
\bigtriM{-0.55}{-0.75}
\triA{0.15}{-1.5}
\triB{0.95}{-1.5}
\node[lab,above=2pt] at (n) {$D\cup F$};
\node[lab,right=3pt] at (m) {$F$};
\node[lab] at (-0.55,-1.8) {$D$};
\node[lab] at (0.15,-2.3) {$F|A$};
\node[lab] at (0.95,-2.3) {$F|B$};
\node[font=\footnotesize,align=center] at (0.2,-3.3) {otherwise};
\end{scope}
\node at (7.1,-5.2) {(b)};
\end{tikzpicture}
\caption{The first stage for the cut $(A,B)$. Blue and orange indicate the presence of leaves in $A$ and $B$, respectively. (a) The upper square is the marked node $u$. The path starts at the lower square $v_0$ with cluster $D_0$ and ends at the right child $c$ of $u$ with cluster $D_3$. The side subtrees along the path have leaf sets $F_1,F_2,F_3$. The left child subtree contains no mark and has leaves on both sides, so we join its two restrictions under a new root. (b) Each of $D$ and $F$ meets both sides of the cut. If one of the two intermediate sets has out complexity at most $k$, we attach $F|A$ and $F|B$ to the tree on $D$ one at a time (left). Otherwise, we join the two restrictions first and attach the resulting subtree as a whole (right). The second case creates one minimal mixed node, and by \zcref{cor:serialize} it occurs only when the record changes.}
\label{fig:stageone}
\end{figure}

We build $O'$ from the leaves upwards, keeping each marked leaf. We consider a marked internal node $u$ and one of its children $c$. If the subtree rooted at $c$ contains no mark, let $F=L_O(c)$. If $F\subseteq A$ or $F\subseteq B$, we keep the subtree at $c$ unchanged. If $F$ meets both $A$ and $B$, we replace the subtree at $c$ by a new root with the roots of $F|A$ and $F|B$ as its two children.

We next consider the case where the subtree rooted at $c$ contains a mark. We start with the rebuilt tree at $v_0$ and follow the path up to $c$. At step $i$, the current tree has leaf set $D=D_{i-1}$, and the side subtree has leaf set $F=F_i$. If $F\subseteq A$ or $F\subseteq B$, we attach the original side subtree to the tree on $D$ by making their roots the children of a new root. If $F$ meets both $A$ and $B$, we use one of the two constructions in \zcref{fig:stageone}(b). We attach the restrictions one at a time if $D$ meets both sides of the cut and $q(D\cup(F\cap C))\le k$ for some $C\in\{A,B\}$. We then choose any such $C$, attach $F|C$ to the tree on $D$, and attach the other restriction to the resulting tree, creating a new root at each attachment. We treat the remaining case by first joining $F|A$ and $F|B$ under a common parent. We then make this parent and the root of the tree on $D$ the children of a new root. In either case the resulting leaf set is $D_i=D\cup F$.

We complete the construction at $u$ by making the roots of the two rebuilt subtrees the children of $u$. The cluster at $u$ is unchanged.

We now verify that $\wdt(O')\le k$. Every cluster of $O$ retained in $O'$ has out complexity at most $k$. This includes each $D_i$ and the set $F$ obtained when we join the two restrictions under a common parent. By \zcref{clm:restrict-shoot}, each cluster inside either restriction also has out complexity at most $k$. When we attach the restrictions one at a time, we choose the first side $C$ so that the intermediate cluster $D\cup(F\cap C)$ satisfies $q(D\cup(F\cap C))\le k$. This accounts for all clusters of $O'$.

To show that $O'$ satisfies the two conditions in the lemma, we prove the following claims.

\begin{claim}\label{clm:stageone-count}
The number of minimal $X$-mixed nodes in $O'$ is at most $3m+\recordbound(k,r,2m)$.
\end{claim}
\begin{clproof}
We first consider the minimal $X$-mixed nodes created along a single path. No such node is created while $D_i$ lies on one side of the cut. If $D_{i-1}$ lies on one side but $D_i$ meets both sides, step $i$ creates at most one such node, either inside the side subtree or at its attachment. Once $D_{i-1}$ meets both sides, attaching a single restriction creates no minimal $X$-mixed node, since the new root has an $X$-mixed child. A further minimal $X$-mixed node can therefore arise only when $F_i$ meets both sides and we attach its two restrictions as a whole. This node is the common parent of the two restrictions. At such a step both orders failed the test, so \zcref{cor:serialize} implies that the records of $D_{i-1}$ and $D_i$ differ.

We now consider all the paths $v_0,\ldots,v_t=c$ in $O$ defined above. They are edge-disjoint, since each runs from a marked node to the child of the first marked node strictly above it. For each edge $v_{i-1}v_i$ on such a path, the subtree rooted at the other child of $v_i$ contains no mark and hence no node of any of these paths. Thus the paths satisfy the hypotheses of \zcref{lem:aggregate}. Since there are at most $2m$ paths and $\wdt(O)\le k$, there are at most $\recordbound(k,r,2m)$ record changes in total. 

Let $c$ be a child of a marked node. If the subtree at $c$ contains no mark, only the root of the rebuilt subtree can be $X$-mixed. Otherwise, the path ending at $c$ contributes at most one further minimal $X$-mixed node, when $D_i$ first meets both sides of the cut. Since the $m$ marked nodes have at most $2m$ children in total, this gives at most $2m$ further nodes. The marked nodes themselves contribute at most $m$ more, giving at most $3m+\recordbound(k,r,2m)$ minimal $X$-mixed nodes in total.
\end{clproof}

\begin{claim}\label{clm:stageone-compatible}
For every $Y\subseteq V(G)$ compatible with $X$, each local replacement in the construction of $O'$ preserves or decreases the number of minimal $Y$-mixed nodes.
\end{claim}
\begin{clproof}
We fix such a set $Y$. By compatibility, one side $C$ of $(Y,V(G)\setminus Y)$ is contained in a side of $(X,V(G)\setminus X)$. After exchanging the names of $A$ and $B$ if necessary, we may assume $C\subseteq A$. The minimal mixed nodes for $Y$ and for $C$ coincide. If the leaf set $F$ of a side subtree is contained in $A$ or in $B$, we keep the subtree and attach it as before. We may therefore assume that $F$ meets both $A$ and $B$. We write $h_F(C)$ for the number of minimal $C$-mixed nodes in the original side subtree on $F$. The minimal $C$-mixed nodes of $F|A$ are pairwise incomparable. Each of them comes from a branching node of the original side subtree with leaves of $A$ in both child subtrees. The corresponding original subtrees are disjoint, and each contains leaves both in $C$ and outside $C$, so each contains a minimal $C$-mixed node of its own. This gives $h_{F|A}(C)\le h_F(C)$, while $F|B$ contains no leaf of $C$.

When both restrictions are joined under a common parent, that parent can be minimal $C$-mixed only if all leaves of $F|A$ belong to $C$. In that case neither restriction contains a minimal $C$-mixed node, while the original subtree on $F$, which has leaves in $C$ and in $B$, contains at least one. Thus replacing the side subtree by the joined restrictions never increases its contribution. Its attachment to $D$, if any, sees the same two child leaf sets as before.

When the two restrictions are attached one after the other to $D$, the set $D$ is $X$-mixed and therefore contains a leaf outside $C$. If $D$ also contains a leaf of $C$, both new attachment nodes have a $C$-mixed child and are not minimal. If $D$ is disjoint from $C$, an attachment node becomes minimal $C$-mixed exactly when all leaves of $F|A$ belong to $C$, and then there is exactly one such node, regardless of the order. In that case the old side subtree already contained at least one minimal $C$-mixed node, while both restrictions contain none. In all other cases the inequality $h_{F|A}(C)\le h_F(C)$ bounds the entire new contribution outside $D$.

Each replacement preserves the leaf set at its top and hence both child clusters of every node above it. No such node becomes or ceases to be minimal $Y$-mixed. The local comparison therefore bounds the change in the entire tree.
\end{clproof}

By \zcref{clm:stageone-count} and $m\le m_0$, we have $h_{O'}(X)\le 3m+\recordbound(k,r,2m)\le h_0=14r+6+k(10r+4)$. Applying \zcref{clm:stageone-compatible} at each replacement gives $h_{O'}(Y)\le h_O(Y)$ for every $Y\subseteq V(G)$ compatible with $X$.
\end{proof}

\begin{corollary}\label{cor:all-minima}
Let $k\ge 1$ and $r\ge 0$ be integers, and let $T$ and $O$ be layouts of the same graph $G$ such that $\wdt(O)\le k$ and every cluster of $T$ has cut rank at most $r$.
Then there is a layout $O_1$ of $G$ of width at most $k$ such that $h_{O_1}(X)\le 14r+6+k(10r+4)$ for every cluster $X$ of $T$.
\end{corollary}
\begin{proof}
We apply \zcref{lem:stageone} once to each cluster of $T$, in any order. Since the cuts of $T$ are pairwise compatible, once the bound holds for a cluster, subsequent applications preserve it.
\end{proof}
\section{Reordering mixed paths and normalizing all cuts}\label{sec:paths}

After the first stage, the target layout has at most $h_0=14r+6+k(10r+4)$ minimal $X$-mixed nodes for every cluster $X$ of $T$. Along a long path of mixed nodes, the leaf sets of successive side subtrees can alternate between $X$ and $V(G)\setminus X$. Separating the two sides can then require many edge deletions even when there are few minimal mixed nodes. We reorder the side subtrees along such paths to bound the number of alternations without increasing the width. We then complete the proof of \zcref{thm:normal}.

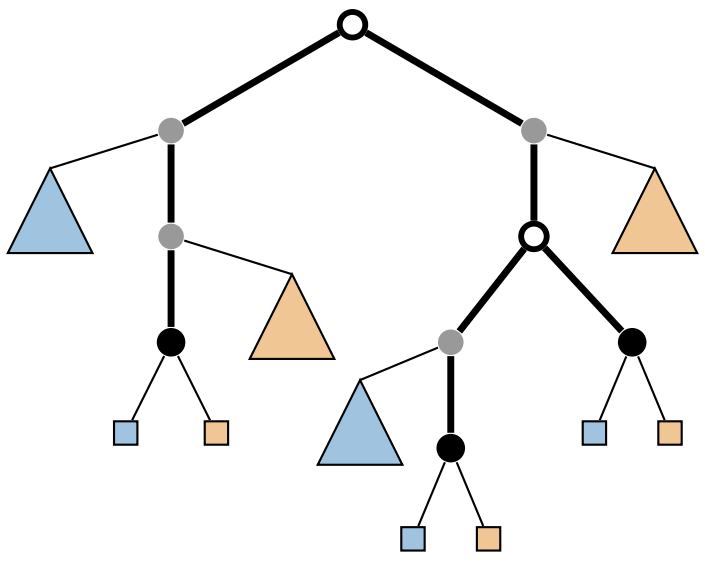
\begin{figure}[t]
\centering
\begin{tikzpicture}[sk/.style={line width=1.3pt},
  one/.style={circle,fill=black!40,inner sep=1.7pt},
  br/.style={circle,draw,line width=1.1pt,fill=white,inner sep=1.7pt},
  mm/.style={circle,fill=black,inner sep=1.9pt},
  la/.style={fill=colA!45,draw,inner sep=2.2pt},
  lb/.style={fill=colB!50,draw,inner sep=2.2pt}]
\node[br] (R) at (0,0) {};
\node[one] (p1) at (-1.2,-0.7) {};
\node[one] (p2) at (-1.2,-1.4) {};
\node[mm] (m1) at (-1.2,-2.1) {};
\node[one] (q1) at (1.2,-0.7) {};
\node[br] (b) at (1.2,-1.4) {};
\node[one] (q2) at (0.65,-2.1) {};
\node[mm] (m2) at (0.65,-2.8) {};
\node[mm] (m3) at (1.85,-2.1) {};
\draw[sk] (R)--(p1)--(p2)--(m1) (R)--(q1)--(b)--(q2)--(m2) (b)--(m3);
\draw (p1)--(-2.0,-0.95); \triA{-2.0}{-0.95}
\draw (p2)--(-0.4,-1.65); \triB{-0.4}{-1.65}
\draw (q1)--(2.0,-0.95); \triB{2.0}{-0.95}
\draw (q2)--(0.05,-2.35); \triA{0.05}{-2.35}
\node[la] (x1) at (-1.5,-2.7) {}; \node[lb] (y1) at (-0.9,-2.7) {};
\draw (m1)--(x1) (m1)--(y1);
\node[la] (x2) at (0.4,-3.4) {}; \node[lb] (y2) at (0.9,-3.4) {};
\draw (m2)--(x2) (m2)--(y2);
\node[la] (x3) at (1.6,-2.7) {}; \node[lb] (y3) at (2.1,-2.7) {};
\draw (m3)--(x3) (m3)--(y3);
\end{tikzpicture}
\caption{The $X$-mixed skeleton of a layout, that is, the subtree formed by the mixed nodes. Minimal mixed nodes are black, nodes with two mixed children are white, and nodes with one mixed child are gray. Blue and orange indicate leaves in $X$ and $V(G)\setminus X$, respectively. The gray nodes form the paths reordered in \zcref{lem:blockshuffle}.}
\label{fig:skeleton}
\end{figure}

Let $U$ be a layout of a graph $G$, and let $X$ be a nonempty proper subset of $V(G)$. In the proof of \zcref{thm:normal}, we take $X$ to be a proper cluster of the input layout $T$. The \emph{$X$-mixed skeleton} of $U$ is the subtree induced by all $X$-mixed nodes. It contains the root, and its leaves are the minimal $X$-mixed nodes, as in \zcref{fig:skeleton}. If there are $h=h_U(X)$ minimal mixed nodes, exactly $h-1$ mixed nodes have two mixed children. Every other internal node of the skeleton has exactly one mixed child. The cluster of its other child lies entirely in $X$ or entirely in $V(G)\setminus X$. The subgraph induced by the nodes with exactly one mixed child is a disjoint union of paths, including possible one-node paths.

To count these paths, we suppress all nodes with exactly one child in the skeleton. The resulting rooted full binary tree has $h$ leaves and $2h-2$ edges. For each path that does not contain the root of $U$, suppression creates an edge joining the parent of its top node to the mixed child of its bottom node. Distinct such paths yield distinct edges. If the root of $U$ has exactly one mixed child, one path contains the root. Suppressing the nodes of this path makes the mixed child of its bottom node the new root and creates no edge. Thus there are at most $(2h-2)+1=2h-1$ paths in total.

We list the nodes of one such path as $v_1,\ldots,v_m$ from bottom to top. Let $D$ be the subtree rooted at the mixed child of $v_1$. For $1\le i\le m$, let $F_i$ be the \emph{side subtree} rooted at the child of $v_i$ whose cluster lies on one side of the cut. We also use $D$ and $F_i$ for their leaf sets. With $S_0$ denoting the cluster below the path, the cluster $S_i=L_U(v_i)$ at each path node is given by
\[
   S_0=D,\qquad S_i=D\cup F_1\cup\cdots\cup F_i\quad(1\le i\le m).
\]
If the root has exactly one mixed child, we keep the subtree at the other child in place and reorder only the part of the path below the root. Every path to be reordered then has a fixed parent immediately above it. An empty path requires no change.

\subsection{Bounding the total number of blocks}

As before we write $A=X$ and $B=V(G)\setminus X$. For $C\in\{A,B\}$, a \emph{block} on side $C$ is a maximal consecutive sequence of side subtrees on the path whose leaves all lie in $C$. A \emph{shuffle} is a permutation of the blocks that retains the order within each block, preserves the relative order of the side subtrees on each side of the cut, and fixes the first and last blocks. Adjacent blocks on the same side then merge into one block. Only the clusters $S_i$ of the nodes on the path can change during a shuffle. A new cluster $S_i$ might satisfy $q(S_i)>k$.

\begin{lemma}\label{lem:blockshuffle}
For integers $k\ge 1$ and $r,t\ge 0$, let
$\blockbound(k,r,t)=(4k+3)\bigl((k+3)t+2(k+1)r\bigr)$.
Let $U$ be a layout of a graph $G$ of width at most $k$, and let $X$ be a nonempty proper subset of $V(G)$ with cut rank at most $r$. Let $P_1,\ldots,P_t$ be the path components of the subgraph of $U$ induced by the non-root nodes with exactly one $X$-mixed child. There is a choice of one shuffle on each $P_i$ such that applying the shuffles one path at a time preserves width at most $k$ and yields a layout $U'$ of $G$ with at most $\blockbound(k,r,t)$ blocks in total on these paths.
\end{lemma}
\begin{proof}

Let $A=X$ and $B=V(G)\setminus X$. We extend each $P_i$ downwards by the edge from its bottom node to its mixed child. These $t$ extended paths are edge-disjoint. Let $F$ be the union of their edge sets. If $vu\in F$ with parent $v$ and child $u$, then all leaves below the other child of $v$ lie on one side of the cut, so neither the edge to that child nor any edge in its subtree belongs to $F$. By \zcref{lem:aggregate}, there are at most $\recordbound(k,r,t)$ edges $vu\in F$ for which the clusters $L_U(v)$ and $L_U(u)$ have different records. On each path we keep the first and last blocks in place. For each such edge $vu$, we also keep in place the block containing the side subtree rooted at the other child of $v$. Let $b^*$ be the total number of blocks kept in place across all $t$ paths. Then $b^*\le \recordbound(k,r,t)+2t$. The remaining blocks form at most $b^*+t$ intervals across all the paths. We shuffle each interval separately.

We fix one such interval and let $S_{00}$ be the cluster just before its first side subtree is added. We list the leaf sets of the side subtrees in their original bottom-to-top order as $F^A_1,\ldots,F^A_a$ on side $A$ and $F^B_1,\ldots,F^B_b$ on side $B$. We set $A_0=S_{00}\cap A$ and $B_0=S_{00}\cap B$, and define
\[
 A_i=A_{i-1}\cup F^A_i \quad (1\le i\le a),\qquad
 B_j=B_{j-1}\cup F^B_j \quad (1\le j\le b).
\]
At position $(i,j)$, the first $i$ side subtrees from the $A$ list and the first $j$ from the $B$ list have been added to the starting cluster, giving the leaf set $S_{ij}=A_i\cup B_j$.

Every step in the original interval preserves the record, so $S_{00}$ and $S_{ab}$ have the same record. We apply \zcref{lem:rectangle} to the chains $A_0\subseteq\cdots\subseteq A_a$ and $B_0\subseteq\cdots\subseteq B_b$. Writing $d=d(S_{00})$, we obtain
\[
  q(S_{ij})=r_A(i)+r_B(j)-d \qquad (0\le i\le a,\ 0\le j\le b).
\]
At every original position $(i,j)$, both $r_A(i)$ and $r_B(j)$ count at most $q(S_{ij})\le k$ distinct external neighborhoods. Every value of $i$ and every value of $j$ occurs along the original sequence, so both functions take integer values in $[0,k]$.

\begin{claim}\label{clm:interval-runs}
There is an ordering $F'_1,\ldots,F'_{a+b}$ of the leaf sets of the side subtrees in this interval obtained by permuting whole blocks while preserving the relative order of the side subtrees on each side of the cut, such that 
\begin{itemize}
\item there are at most $4k+1$ indices $p$ with $1\le p<a+b$ for which $F'_p$ and $F'_{p+1}$ lie on opposite sides of $(A,B)$, and
\item $q\!\left(S_{00}\cup\bigcup_{p=1}^{\ell}F'_p\right)\le k$ for every $\ell\in\{0,\ldots,a+b\}$.
\end{itemize}
\end{claim}
\begin{clproof}
An \emph{$A$-move} appends a nonempty initial segment of the remaining $A$-blocks to the new sequence. We take these blocks in their original order and add the side subtrees of each block one at a time in their original order. If the move starts at $(i,j)$ and adds $\ell$ side subtrees, it visits $(i+1,j),\ldots,(i+\ell,j)$. A \emph{$B$-move} is defined analogously and visits $(i,j+1),\ldots,(i,j+\ell)$.

We number the original blocks of this interval from $1$ to $m$. For $0\le s\le m$, let $(i_s,j_s)$ count the side subtrees on $A$ and on $B$, respectively, in the first $s$ blocks. We call these positions the \emph{block boundaries}, including $(i_0,j_0)=(0,0)$ and $(i_m,j_m)=(a,b)$. As $i$ increases, $r_A(i)$ can rise or fall. Its running minimum through boundary $s$ is $\min_{0\le u\le s}r_A(i_u)$, which can only stay the same or decrease.

We start the new sequence at $(0,0)$ and read the original blocks one at a time. We maintain two initially empty lists, one for each side. When we read block $s$, we add it to the end of the list for its side. Thus each list contains exactly the blocks on that side that we have read but have not yet appended to the new sequence.

Suppose that $r_A(i_s)<\min_{0\le u<s}r_A(i_u)$. We make one $A$-move using all blocks on the $A$-list and then clear that list. The first coordinate now equals $i_s$. We use the same rule for the $B$-list when $r_B(j_s)$ reaches a new strict minimum. If neither minimum decreases, the blocks stay on their lists and the scan continues.

We consider an $A$-move at boundary $s$. Let $j^*$ be the number of side subtrees on $B$ already appended to the new sequence. This coordinate stays fixed throughout the move. The second coordinate starts at $j_0=0$ and changes to $j_v$ whenever $r_B(j_v)$ reaches a new strict minimum at an original boundary $v$. Hence $r_B(j^*)=\min_{0\le v<s}r_B(j_v)$. We fix a block appended in this move and let $u$ be the original boundary just before that block. Since $u<s$, the minimum includes $r_B(j_u)$, so $r_B(j^*)\le r_B(j_u)$.

We now consider any side subtree in this block. Immediately after it is appended, the first coordinate $i$ is the same in both sequences because the relative order on $A$ is preserved. The second coordinate is $j^*$ in the new sequence and $j_u$ in the original sequence. Substituting the inequality above into the additive formula gives
\[
 q(S_{i,j^*})=r_A(i)+r_B(j^*)-d
 \le r_A(i)+r_B(j_u)-d=q(S_{i,j_u})\le k,
\]
where the last inequality holds because $S_{i,j_u}$ is a cluster of the original layout of width at most $k$. The same argument applies to a $B$-move.

The running minima of $r_A$ and $r_B$ each decrease at most $k$ times. Thus at most $2k$ moves reach the first coordinate minimizing $r_A$ and the first coordinate minimizing $r_B$ among all block boundaries.

We start with an empty suffix at $(a,b)$ and read the original blocks backwards from $m$ to $1$. After reading block $s+1$, we reach its left boundary $s$. We extend the suffix whenever $r_A(i_s)<\min_{s<v\le m}r_A(i_v)$. We do so by prepending, in their original left-to-right order, all $A$-blocks that we have read in this backward scan but have not yet added to the suffix. We use the same rule for $B$ with $r_B(j_s)$. When we prepend $A$-blocks, the fixed second coordinate $j^*$ satisfies $r_B(j^*)=\min_{s<v\le m}r_B(j_v)$. This minimum is at most the value of $r_B$ at the original right boundary of each of those blocks, so the same width comparison applies. Each side sets a new strict minimum at most $k$ times. Since ties do not trigger a move, the resulting suffix starts at the last minimizing coordinate on each side and runs to $(a,b)$ in at most $2k$ moves.

We connect the two sequences using at most one $A$-move followed by at most one $B$-move. We advance $i$ from the first index minimizing $r_A$ to the last and then do the same for $j$ and $r_B$. During the $A$-move $r_B(j)$ is at its global boundary minimum, and during the $B$-move $r_A(i)$ is at its global boundary minimum. The same width bound therefore applies. The resulting order uses every original block once. There are at most $2k+2+2k=4k+2$ moves, and each move adds side subtrees on a single side of the cut. Thus the side can change only between consecutive moves, at most $4k+1$ times.
\end{clproof}

Every block kept in place starts with the same leaf set as before the shuffle, so all clusters within that block are unchanged. Clusters inside the side subtrees, inside $D$, and above the path also keep their leaf sets. Shuffling one path preserves its bottom and top leaf sets and all side subtrees, so every other path retains its original cluster sequence. By \zcref{clm:interval-runs}, each interval has at most $4k+2$ blocks, since each block after the first begins with a change of side. Counting the at most $b^*+t$ intervals and the $b^*$ fixed blocks bounds the total number of blocks by
\[
 b^*+(b^*+t)(4k+2)
 \le (4k+3)(b^*+t)
 \le (4k+3)\bigl(\recordbound(k,r,t)+3t\bigr)=\blockbound(k,r,t). \qedhere
\]
\end{proof}

\subsection{Preserving previously processed cuts}

A \emph{factor} of $U$ is a cluster $L_U(u)$ or a difference $L_U(u)\setminus L_U(v)$, where $v$ is a proper descendant of $u$. We separate $L_U(u)$ from its complement by deleting the edge joining $u$ to its parent if $u$ has one. We separate $L_U(u)\setminus L_U(v)$ from its complement by also deleting the edge joining $v$ to its parent. The proof of \zcref{thm:normal} writes each cluster of $T$ as a union of few factors. When later clusters are processed, the tree changes, and the next lemma shows that the factors chosen for earlier clusters survive. Korhonen and Soko{\l}owski prove analogous statements for boundary-preserving shuffles of rank decompositions~\cite[Lemmas~9.23 and~9.24]{KS}. The following proof gives the two properties needed here directly in terms of leaf sets.

\begin{lemma}\label{lem:factorpres}
Let $U$ be a layout of a graph $G$, and let $\varnothing\ne X\subsetneq V(G)$. Let $P$ be a path component of the subgraph of $U$ induced by the non-root nodes with exactly one $X$-mixed child. If $U'$ is obtained from $U$ by a shuffle on $P$, then the following hold.
\begin{enumerate}[label=\textup{(\roman*)}]
\item For every $Y\subseteq V(G)$ compatible with $X$, $U$ and $U'$ have the same number of minimal $Y$-mixed nodes, that is, $h_{U'}(Y)=h_U(Y)$.
\item Every factor of $U$ contained in $X$ or in $V(G)\setminus X$ is also a factor of $U'$.
\end{enumerate}
\end{lemma}

\begin{proof}
We write $D$ for the leaf set of the subtree rooted at the mixed child of the bottom node of $P$. For (i), compatibility implies that one of $Y$ and $V(G)\setminus Y$, say $C$, is contained in one side of $(X,V(G)\setminus X)$. A cluster meets both sides of the cut of $C$ exactly when it meets both sides of the cut of $Y$. Thus in either layout the $C$-mixed nodes and the $Y$-mixed nodes coincide, as do the minimal ones. Since $D$ is $X$-mixed, it contains a leaf outside $C$. If $D$ also contains a leaf in $C$, every node on the path has a $C$-mixed child and is not minimal $C$-mixed. If $D$ is disjoint from $C$, we consider the first side subtree meeting $C$, if any. Its attachment creates a minimal $C$-mixed node precisely when all its leaves lie in $C$, and all later attachments have a $C$-mixed child. All side subtrees meeting $C$ lie on the same side of $(X,V(G)\setminus X)$. The shuffle preserves their relative order, so the first one meeting $C$, if any, is the same. The nodes inside $D$ and inside each side subtree are unchanged, as are the leaf sets on either side of every node above the path. It follows that $h_{U'}(Y)=h_{U'}(C)=h_U(C)=h_U(Y)$.

We prove (ii) by considering a factor of $U$ contained in one side of $(X,V(G)\setminus X)$. We write $F_1,\ldots,F_m$ for the leaf sets of the side subtrees in their original order and set $S_0=D$ and $S_i=S_{i-1}\cup F_i$ for $1\le i\le m$. Since every $S_i$ contains $D$, it meets both sides of the cut. Thus, if the factor is a cluster, its node lies outside the path and the cluster is preserved. If the factor is $S_i\setminus S_j$ with $j<i$, then $F_{j+1},\ldots,F_i$ all lie on the side containing the factor. They form a contiguous part of a single block and remain consecutive after the shuffle, so their union is again the difference of two nested clusters.

If only the upper cluster of the difference is a path cluster $S_i$, the lower cluster lies inside $D$, since removing a cluster that lies inside a side subtree would leave all of $D$ in the difference. Thus $F_1,\ldots,F_i$ all lie on the side containing the factor. They belong to the first block, which is kept in place, so $S_i$ is unchanged. If only the lower cluster is a path cluster $S_j$, the upper cluster contains $S_m$. Then $F_{j+1},\ldots,F_m$ all lie on the side containing the factor and belong to the last block, which is kept in place, so $S_j$ is unchanged. When these runs are empty it suffices that $S_0$ and $S_m$ are unchanged. Finally, if neither cluster lies on the path, both keep their leaf sets. This proves the assertion for every factor.
\end{proof}

\subsection{Proof of Theorem~\ref{thm:normal}}

\begin{proof}[Proof of \zcref{thm:normal}]
We recall from \zcref{cor:all-minima} that we may choose an initial layout of width at most $k$ with at most $h_0=14r+6+k(10r+4)$ minimal $X$-mixed nodes for every cluster $X$ of $T$. We write $U$ for the current layout. We process the proper clusters of $T$ in an order such that each cluster is processed after all its proper subclusters. For the current cluster $X$, we apply \zcref{lem:blockshuffle} to all of its mixed paths. The subtree below each path and the leaf set at the top of each path are preserved, so the paths still fit together at their ends. Since every cluster $Y$ of $T$ is compatible with $X$, part~(i) of \zcref{lem:factorpres} shows that each shuffle preserves $h_U(Y)$. Thus the bound $h_U(Y)\le h_0$ holds throughout.

We now identify pairwise disjoint factors of the reordered layout $U$ whose union is the fixed cluster $X$ of $T$. On each reordered path, every block on side $X$ contributes one factor, namely the difference of the path clusters just after and just before the block. At each minimal $X$-mixed node, exactly one of the two child clusters is contained in $X$. We take that cluster as a factor. If we kept a side subtree at the root and all its leaves lie in $X$, its leaf set is one more factor.

To see that these factors partition $X$, let $x\in X$ and let $v$ be its lowest $X$-mixed ancestor. The child cluster of $v$ containing $x$ lies entirely in $X$. If $v$ is minimal $X$-mixed or is the root, this cluster is itself one of the factors. Otherwise, it is the leaf set of a side subtree in a unique block on side $X$. Thus $x$ belongs to exactly one of the listed factors. We write $b_P$ for the number of blocks remaining on path $P$ and let $h=h_U(X)\le h_0$. The number of factors is at most
\[
                       \sum_P b_P+h+1\le \blockbound(k,r,2h-1)+h+1\le \blockbound(k,r,2h_0)+h_0+1,
\]
since there are at most $2h-1$ nonempty paths and $\blockbound(k,r,t)$ is increasing in $t$. Every cluster $Y$ processed earlier is contained in $X$ or disjoint from $X$. Hence every factor in the partition of $Y$ lies on one side of the cut of $X$, and it survives the current shuffles by \zcref{lem:factorpres}. If a cluster containing $X$ were processed before $X$, one of its factors could meet both $X$ and its complement, and \zcref{lem:factorpres} would not apply.

We now consider the final layout $U$. Its width is at most $k$, since every shuffle preserves the width bound. For every proper cluster $X$ of $T$, the factors chosen for $X$ are still factors of $U$ and partition $X$. We delete the at most two boundary edges of each of them. In each remaining component, all leaves have the same membership in each factor and hence the same membership in $X$. We obtain
\[
    \lambda_U(X)\le 2\bigl(\blockbound(k,r,2h_0)+h_0+1\bigr).
\]
For $X=V(G)$ we have $\lambda_U(V(G))=0$, so we may take $p(k,r)=2\bigl(\blockbound(k,r,2h_0)+h_0+1\bigr)$ for all clusters. For $k\ge1$, the bounds above give $h_0=O((r+1)k)$ and $\blockbound(k,r,t)=O((t+r)k^2)$, whence $p(k,r)=O((r+1)k^3)$.
\end{proof}

\section{Finding a layout with bounded separation cost}\label{sec:algorithm}

The proof of \zcref{thm:normal} uses the unknown target layout $O$. We now show how to find a target layout using only $G$ and $T$. By \zcref{lem:routing}, bounding $\lambda_U(X)$ for every cluster $X$ of $T$ is equivalent to bounding the number of edges of $U$ routed through each edge of $T$. We use this characterization in \zcref{prop:boundedsearch} to search for $U$ by dynamic programming on $T$.

\subsection{Drawing a target layout on the input layout}

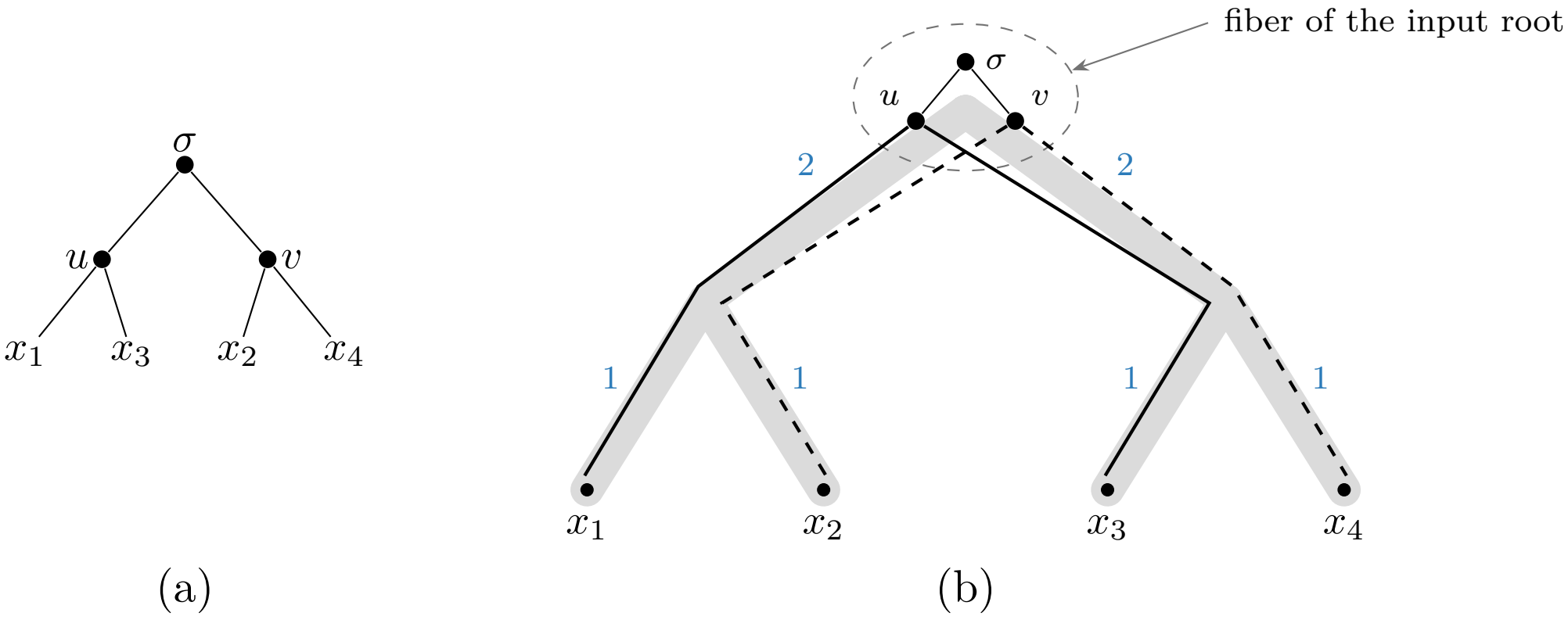
\begin{figure}[t]
\centering
\begin{tikzpicture}[tn/.style={circle,fill=black,inner sep=1.5pt},
  lf/.style={font=\small,inner sep=1pt}]
\begin{scope}
\node[tn] (r) at (0,0) {};
\node[tn] (p) at (-0.7,-0.8) {};
\node[tn] (q) at (0.7,-0.8) {};
\node[lf] (a) at (-1.35,-1.6) {$x_1$};
\node[lf] (c) at (-0.45,-1.6) {$x_3$};
\node[lf] (b) at (0.45,-1.6) {$x_2$};
\node[lf] (d) at (1.35,-1.6) {$x_4$};
\draw (r)--(p) (r)--(q) (p)--(a) (p)--(c) (q)--(b) (q)--(d);
\node[lf,above=2pt] at (r) {$\sigma$};
\node[lf,left=2pt] at (p) {$u$};
\node[lf,right=2pt] at (q) {$v$};
\node at (0,-3.6) {(a)};
\end{scope}
\begin{scope}[xshift=6.6cm,yshift=0.45cm]
\coordinate (R) at (0,0); \coordinate (T1) at (-2.2,-1.6); \coordinate (T2) at (2.2,-1.6);
\coordinate (A) at (-3.2,-3.2); \coordinate (B) at (-1.2,-3.2); \coordinate (C) at (1.2,-3.2); \coordinate (D) at (3.2,-3.2);
\draw[black!14,line width=8pt,line cap=round] (R)--(T1) (R)--(T2) (T1)--(A) (T1)--(B) (T2)--(C) (T2)--(D);
\draw[dashed,black!55] (0,0.12) ellipse (0.95 and 0.62);
\node[tn] (r) at (0,0.42) {};
\node[tn] (p) at (-0.42,-0.08) {};
\node[tn] (q) at (0.42,-0.08) {};
\draw (r)--(p) (r)--(q);
\node[font=\scriptsize,right=1pt] at (r) {$\sigma$};
\node[font=\scriptsize,above left=0pt] at (p) {$u$};
\node[font=\scriptsize,above right=0pt] at (q) {$v$};
\draw[thick] (p) -- ($(T1)+(-0.06,0.12)$) -- ($(A)+(-0.02,0.12)$);
\draw[thick,dashed] (q) -- ($(T1)+(0.14,-0.02)$) -- ($(B)+(0.02,0.12)$);
\draw[thick] (p) -- ($(T2)+(-0.14,-0.02)$) -- ($(C)+(-0.02,0.12)$);
\draw[thick,dashed] (q) -- ($(T2)+(0.06,0.12)$) -- ($(D)+(0.02,0.12)$);
\foreach \X/\n in {A/1,B/2,C/3,D/4}{\fill (\X) circle (1.6pt); \node[lf,below=5pt] at (\X) {$x_{\n}$};}
\node[font=\scriptsize,colA] at (-1.35,-0.45) {$2$};
\node[font=\scriptsize,colA] at (1.35,-0.45) {$2$};
\node[font=\scriptsize,colA] at (-3.0,-2.25) {$1$};
\node[font=\scriptsize,colA] at (-1.4,-2.25) {$1$};
\node[font=\scriptsize,colA] at (1.4,-2.25) {$1$};
\node[font=\scriptsize,colA] at (3.0,-2.25) {$1$};
\draw[black!55,-{Stealth[length=4pt]}] (2.05,0.75) node[right,font=\scriptsize,black] {fiber of the input root} -- (0.9,0.35);
\node at (0,-4.05) {(b)};
\end{scope}
\end{tikzpicture}
\caption{(a) A target layout $U$. (b) The placement of $U$ on the input layout $T=((x_1,x_2),(x_3,x_4))$, drawn in thick gray, given by \zcref{lem:routing}. The nodes $\sigma,u,v$ form the fiber of the root of $T$. The solid routes start at $u$ and the dashed routes at $v$. Blue numbers are congestions. The edge above the cluster $\{x_1,x_2\}$ carries two routes, matching $\lambda_U(\{x_1,x_2\})=2$. \zcref{fig:port-graph} shows how to represent these routes by ports.}
\label{fig:placement}
\end{figure}

Throughout this subsection, let $T$ and $U$ be layouts of the same graph $G$. A \emph{placement} of $U$ on $T$ is a map $\pi\colon V(U)\to V(T)$ such that $\pi(x)=x$ for every leaf $x\in V(G)$. Each edge $uv$ of $U$ is then \emph{routed} along the unique path in $T$ from $\pi(u)$ to $\pi(v)$. If the endpoints have the same image, this path has length zero. The \emph{congestion} of an edge of $T$ is the number of edges of $U$ routed through it, and the \emph{fiber} of a node $t$ of $T$ is the set $\pi^{-1}(t)$ of nodes of $U$ placed at $t$. \zcref{fig:placement} shows an example.

\begin{lemma}\label{lem:routing}
Let $T$ and $U$ be layouts of the same graph $G$, and let $p\ge0$ be an integer. The following are equivalent.
\begin{enumerate}[label=\textup{(\roman*)}]
\item $\lambda_U(X)\le p$ for every cluster $X$ of $T$.
\item There is a placement $\pi$ of $U$ on $T$ under which every edge of $T$ has congestion at most $p$.
\end{enumerate}
Every placement $\pi$ satisfying \textup{(ii)} has $|\pi^{-1}(t)|\le 3p+1$ for every node $t$ of $T$.
\end{lemma}
\begin{proof}
For $S\subseteq V(U)$, we write $\delta(S)$ for the number of edges of $U$ with exactly one endpoint in $S$. For every $X\subseteq V(G)$, the separation cost can be written as
\[
 \lambda_U(X)=\min\{\delta(S): S\subseteq V(U),\ S\cap V(G)=X\}.
\]

Here $S\cap V(G)$ is the set of leaves of $U$ that belong to $S$. We call a set $S$ attaining this minimum a \emph{minimizer} for $X$ and write $S_X$ for the intersection of all minimizers for $X$. The function $\delta$ is submodular, so the union and the intersection of two minimizers for the same $X$ are again minimizers. Hence $S_X$ is the unique inclusion-minimal minimizer.

If $X\subseteq Y$, then
\[
 (S_X\cap S_Y)\cap V(G)=X\cap Y=X,\qquad
 (S_X\cup S_Y)\cap V(G)=X\cup Y=Y.
\]
Thus $S_X\cap S_Y$ and $S_X\cup S_Y$ are candidates in the minimizations for $X$ and $Y$, respectively. By submodularity, both attain the respective minima. Since $S_X$ is inclusion-minimal, $S_X\cap S_Y=S_X$, so $S_X\subseteq S_Y$. If $X$ and $Y$ are disjoint, symmetry and submodularity of $\delta$ give
\[
 \delta(S_X\setminus S_Y)+\delta(S_Y\setminus S_X)
 \le \delta(S_X)+\delta(S_Y).
\]
Since $X$ and $Y$ are disjoint, $(S_X\setminus S_Y)\cap V(G)=X$ and $(S_Y\setminus S_X)\cap V(G)=Y$. The inequality therefore makes both differences minimizers, and the inclusion-minimality of $S_X$ and $S_Y$ gives $S_X\cap S_Y=\varnothing$.

Since $U$ is connected, $S_{V(G)}=V(U)$. By the two properties just shown, for each node $u$ of $U$ the clusters $X$ of $T$ with $u\in S_X$ form a nonempty chain, namely the clusters of the nodes on a path from the root of $T$ downwards. We place $u$ at the deepest node $t$ of $T$ with $u\in S_{L_T(t)}$. Every leaf is placed at its own leaf. For each node $t$ of $T$, the nodes of $U$ placed at $t$ or below $t$ are exactly those in $S_{L_T(t)}$. For each non-root node $t$, the edge above $t$ carries exactly the edges of $U$ with one endpoint in this set and the other outside it. Its congestion is therefore $\delta(S_{L_T(t)})=\lambda_U(L_T(t))$. Conversely, under any placement, the set $Z_t$ of nodes of $U$ placed at $t$ or below $t$ satisfies $Z_t\cap V(G)=L_T(t)$, and the congestion of the edge above $t$ equals $\delta(Z_t)\ge\lambda_U(L_T(t))$. Every edge of $T$ lies above a non-root node. The root cluster $V(G)$ also satisfies the bound since $\lambda_U(V(G))=0$. This proves the first statement of the lemma.

If $|V(G)|=1$, the unique fiber has size $1\le 3p+1$. We now assume that $|V(G)|\ge2$. Then the root of $U$ has degree two, each leaf has degree one, and every other node has degree three. An empty fiber satisfies the bound. A nonempty fiber $Z=\pi^{-1}(t)$ contains at most one leaf of $U$, since the placement fixes all leaves. Thus the sum of the degrees in $U$ of the nodes in $Z$ is at least $3|Z|-3$. Since $U[Z]$ is a forest, it has at most $|Z|-1$ edges. Counting edge ends gives
\[
 \delta(Z)=\sum_{u\in Z}\deg_U(u)-2|E(U[Z])|
 \ge 3|Z|-3-2(|Z|-1)=|Z|-1.
\]
Every edge of $U$ leaving $Z$ is routed through an edge of $T$ incident with $t$, and $t$ has at most three incident edges. Thus $\delta(Z)\le3p$ and $|Z|\le\delta(Z)+1\le3p+1$.
\end{proof}

\subsection{Searching for a target layout by dynamic programming}\label{sec:bounded-dp}

We search for a target layout $U$ equipped with a class encoding of $G$. The encoding specifies adjacency between leaves, and its number of labels bounds $\wdt(U)$ (\zcref{lem:class-encoding}).

Let $a\ge 1$ be an integer and let $T$ be a rooted full binary tree with ordered children, leaf set $X$, and set $I$ of internal nodes. For each $t\in I$, write $t_1$ and $t_2$ for its left and right children, respectively. A \emph{class encoding with $a$ labels} on $T$ is a tuple
\[
  \mathcal E=\bigl(\ell,(\varphi_{t,i})_{t\in I,\,i\in\{1,2\}},(M_t)_{t\in I}\bigr),
\]
where $\ell\colon X\to[a]$ assigns each leaf its initial label, $\varphi_{t,i}\colon[a]\to[a]$ maps labels at $t_i$ to labels at $t$, and $M_t\in\{0,1\}^{a\times a}$ is the adjacency table at $t$.

For each node $t$ and each $x\in L_T(t)$, we define the label $\ell_t(x)$ of $x$ at $t$ recursively by
\[
  \ell_x(x)=\ell(x)
  \qquad\text{and}\qquad
  \ell_t(x)=\varphi_{t,i}\bigl(\ell_{t_i}(x)\bigr)
  \quad\text{if }t\in I\text{ and }x\in L_T(t_i).
\]
To define the encoded graph $G_{\mathcal E}$ on $X$, let $t$ be the lowest common ancestor of two distinct leaves $x,y$, ordered so that $x\in L_T(t_1)$ and $y\in L_T(t_2)$. We set
\[
  xy\in E(G_{\mathcal E})
  \quad\Longleftrightarrow\quad
  M_t\bigl(\ell_{t_1}(x),\ell_{t_2}(y)\bigr)=1.
\]

\begin{lemma}\label{lem:class-encoding}
Let $w\ge 1$ be an integer, let $G$ be an $n$-vertex graph, and let $T$ be a layout of $G$ with ordered children. Then $\wdt(T)\le w$ if and only if $G$ admits a class encoding on $T$ with $w$ labels. In this case, we can construct such an encoding from $G$ and $T$ in $O(w^2n^2)$ time.
\end{lemma}

\begin{proof}
Suppose we have such an encoding. Let $S=L_T(t)$ for a node $t$ of $T$. If two leaves in $S$ have the same label at $t$, they have the same label at every ancestor of $t$. For each $z\in V(G)\setminus S$, their adjacencies to $z$ are therefore determined by the same table entry at the lowest common ancestor of $t$ and $z$. Thus each label used at $t$ represents a single $S$-external neighborhood, although different labels may represent the same one. Hence $q_G(S)\le w$ for every cluster $S$, so $\wdt(T)\le w$.

Conversely, suppose $\wdt(T)\le w$. At each node with cluster $S$, we group the vertices of $S$ by their $S$-external neighborhoods and assign distinct labels in $[w]$ to the classes. This gives each leaf its initial label. Passing from a child to its parent restricts external neighborhoods to the exterior of the parent cluster. Thus each child class lies in a unique parent class, which defines the map on labels.

Vertices in the same class at either child have the same neighbors in the other child cluster. Thus adjacency is constant between each left class and each right class, and we record this value in the table. We fill unused entries of the maps and tables arbitrarily. The table at the lowest common ancestor of any two distinct leaves now gives their adjacency in $G$.

We store the adjacency matrix of $G$ and process $T$ from the leaves upwards, keeping one representative per class. At each internal node with cluster $S$, we temporarily mark the vertices of $S$ by traversing its subtree in $O(n)$ time. We group the at most $2w$ child representatives by comparing their adjacency rows on the unmarked columns. This gives the parent classes and both maps in $O(w^2n)$ time. We fill the table in $O(w^2)$ time using the representatives. Over all $2n-1$ nodes, this takes $O(w^2n^2)$ time.
\end{proof}

\begin{proposition}\label{prop:boundedsearch}
Let $w,b\ge1$ and $p\ge0$ be integers, and let $\xi=(p+1)(w+b+1)$. Let $T$ be a rooted full binary tree with $n$ leaves and an order on the two children of each internal node. Given $T$ and a class encoding on $T$ with $w$ labels, let $G$ be the encoded graph on its leaves.

In time $2^{O(\xi^2)}n$, one can decide whether $G$ has a layout $U$ of width at most $b$ such that $\lambda_U(X)\le p$ for every cluster $X$ of $T$. If such a layout exists, the algorithm returns $U$ and a class encoding of $G$ on $U$ with $b$ labels.
\end{proposition}

\begin{proof}
If $n=1$, the single labeled leaf gives a solution for every $p$. We assume $n\ge2$ below.

We search for a layout $U$ by building a directed graph $H$. The idea is to represent each edge of $U$, directed from parent to child, by a path in $H$. Each time its route crosses an edge of $T$, we insert two new vertices on the path, one at each end of the crossed edge. We call these vertices \emph{ports}. See \zcref{fig:port-graph} for an example.

At each node $t$ of $T$ we reserve $3p+1$ \emph{target positions} for nodes of $U$ and, for each neighbor $s$ of $t$, a separate set of $p$ ports $P_{t,s}^1,\ldots,P_{t,s}^p$. All these positions are distinct. By \zcref{lem:routing}, these bounds suffice for a placement of congestion at most $p$. At most $3p+1$ nodes of $U$ are placed at $t$, and at most $p$ routes cross each incident edge $ts$.

A \emph{local choice} at $t$ selects a set $W_t$ of active positions among the target positions and ports at $t$, and a set $A_t$ of \emph{local arcs} between distinct members of $W_t$. For each active port $P_{t,s}^i$ the choice also specifies a direction for the arc joining it to $P_{s,t}^i$.

The choices at the ends of $ts\in E(T)$ are \emph{consistent} if, for each $i$, the ports $P_{t,s}^i$ and $P_{s,t}^i$ are either both inactive or both active with the same direction specified for their common arc. Let $C_{ts}$ consist of one such arc for each active pair. For consistent choices we define $H$ by
\[
  V(H)=\bigcup_{t\in V(T)} W_t,\qquad
  A(H)=\bigcup_{t\in V(T)} A_t\ \cup\!
       \bigcup_{ts\in E(T)} C_{ts}.
\]
Each matched pair can be oriented independently. We count both kinds of arcs in the following local conditions.
\begin{itemize}
\item Each active port has one incoming and one outgoing arc, exactly one of which is local.
\item Each active target position has one of three possible pairs of indegree and outdegree, namely $(0,2)$ for a root, $(1,2)$ for any other internal node, and $(1,0)$ for a leaf. At each leaf $x$ of $T$ exactly one target position is a leaf, denoted $\hat x$. These are all the target leaves.
\end{itemize}
We call a node with exactly two outgoing arcs a \emph{binary node}.
At each binary target node the local choice orders the two outgoing arcs and specifies the two maps and the adjacency table for $b$ labels. At each target leaf it specifies a label in $[b]$.

The operation of \emph{suppressing} a port $z$ is to replace the path $a\to z\to c$ with the arc $a\to c$ while preserving the child order at $a$.

If consistent local choices on $T$ yield a connected $H$ with exactly one root, then the underlying undirected graph of $H$ is a tree. Indeed, every other vertex has indegree one, so $H$ has $|V(H)|-1$ arcs. We say that these choices \emph{represent} the layout with ordered children obtained by suppressing all ports and identifying each $\hat x$ with $x$.
By the encoding on $H$, we mean the class encoding on the layout obtained by suppressing all ports of $H$.

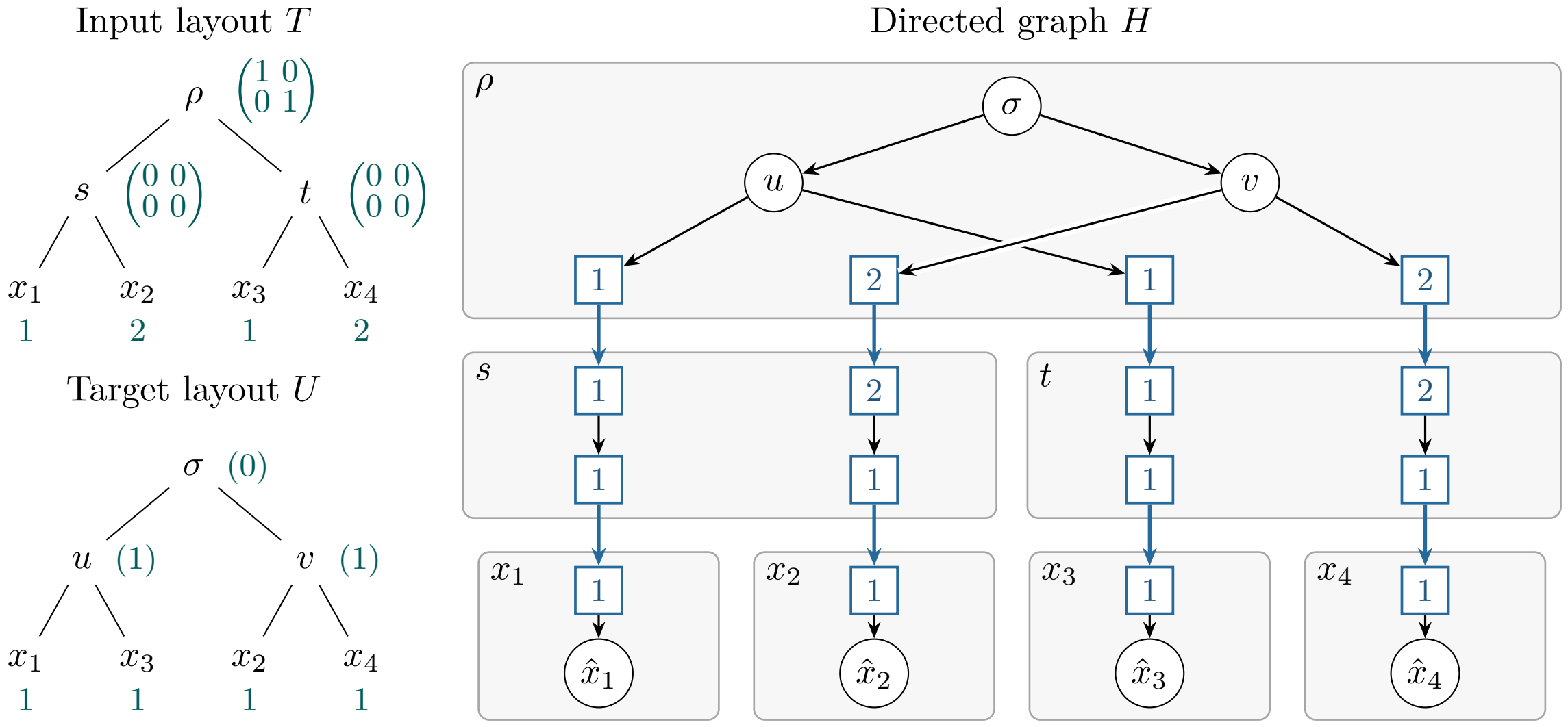
\begin{figure}[t]
\centering
\begin{tikzpicture}[
  font=\small,
  entry/.style={text=teal!72!black,font=\footnotesize,inner sep=0pt},
  adj/.style={entry,anchor=west,xshift=3.6pt},
  leaflabel/.style={entry,anchor=north,yshift=-0.8pt},
  tree/.style={inner sep=1pt,minimum size=4.6mm},
  host/.style={rounded corners=3pt,draw=black!35,fill=black!3,line width=0.5pt},
  hostlabel/.style={anchor=north west,inner sep=3pt},
  target/.style={circle,draw,fill=white,inner sep=0pt,minimum size=5.6mm},
  port/.style={draw=colA!85!black,fill=white,text=colA!70!black,
    line width=0.7pt,inner sep=0pt,minimum size=4.5mm,font=\footnotesize},
  localarc/.style={-{Stealth[length=4.6pt,width=3.6pt]},line width=0.6pt},
  across/.style={-{Stealth[length=5pt,width=4pt]},draw=colA!85!black,line width=1pt}]
\node at (0,0) {Input layout $T$};
\node[tree] (Tr) at (0,-0.73) {$\rho$};
\node[tree] (Ts) at (-1.08,-1.63) {$s$};
\node[tree] (Tt) at ( 1.08,-1.63) {$t$};
\draw (Tr)--(Ts) (Tr)--(Tt);
\node at (0,-3.56) {Target layout $U$};
\node[tree] (Ur) at (0,-4.29) {$\sigma$};
\node[tree] (Uu) at (-1.08,-5.19) {$u$};
\node[tree] (Uv) at ( 1.08,-5.19) {$v$};
\draw (Ur)--(Uu) (Ur)--(Uv);
\foreach \x/\i/\j/\parentT/\parentU in
  {-1.62/1/1/Ts/Uu,-0.54/2/3/Ts/Uu,0.54/3/2/Tt/Uv,1.62/4/4/Tt/Uv}{
  \node[tree] (Tx\i) at (\x,-2.60) {$x_{\i}$};
  \node[tree] (Ux\j) at (\x,-6.16) {$x_{\j}$};
  \draw (\parentT)--(Tx\i) (\parentU)--(Ux\j);
}
\begin{scope}
\setlength{\arraycolsep}{1.5pt}
\renewcommand{\arraystretch}{0.76}
\node[adj,yshift=2.3pt] at (Tr.east) {$\begin{pmatrix}1&0\\0&1\end{pmatrix}$};
\foreach \z in {Ts,Tt}
  \node[adj,yshift=-0.8pt] at (\z.east) {$\begin{pmatrix}0&0\\0&0\end{pmatrix}$};
\node[adj,xshift=-1.6pt] at (Ur.east) {$(0)$};
\foreach \z in {Uu,Uv}
  \node[adj,xshift=-1.6pt] at (\z.east) {$(1)$};
\end{scope}
\foreach \i/\a in {1/1,2/2,3/1,4/2}{
  \node[leaflabel] at (Tx\i.south) {$\a$};
  \node[leaflabel] at (Ux\i.south) {$1$};
}
\begin{scope}[xshift=7.9cm]
\node at (0,0) {Directed graph $H$};
\draw[host] (-5.30,-0.38) rectangle (5.30,-2.85);
\node[hostlabel] at (-5.30,-0.38) {$\rho$};
\draw[host] (-5.30,-3.18) rectangle (-0.15,-4.78);
\node[hostlabel] at (-5.30,-3.18) {$s$};
\draw[host] (0.15,-3.18) rectangle (5.30,-4.78);
\node[hostlabel] at (0.15,-3.18) {$t$};
\node[target] (Hr) at (0,-0.80) {$\sigma$};
\node[target] (Hu) at (-2.30,-1.54) {$u$};
\node[target] (Hv) at ( 2.30,-1.54) {$v$};
\draw[localarc] (Hr) -- (Hu);
\draw[localarc] (Hr) -- (Hv);
\foreach \x/\i/\k in {-3.99/1/1,-1.33/2/2,1.33/3/1,3.99/4/2}{
  \draw[host] (\x-1.16,-5.11) rectangle (\x+1.16,-6.73);
  \node[hostlabel] at (\x-1.16,-5.11) {$x_{\i}$};
  \node[port] (A\i) at (\x,-2.48) {$\k$};
  \node[port] (B\i) at (\x,-3.55) {$\k$};
  \node[port] (C\i) at (\x,-4.41) {$1$};
  \node[port] (D\i) at (\x,-5.48) {$1$};
  \node[target,minimum size=6.6mm] (Hx\i) at (\x,-6.28) {$\hat x_{\i}$};
  \draw[across] (A\i) -- (B\i);
  \draw[localarc] (B\i) -- (C\i);
  \draw[across] (C\i) -- (D\i);
  \draw[localarc] (D\i) -- (Hx\i);
}
\draw[localarc] (Hu) -- (A1);
\draw[localarc] (Hu) -- (A3);
\draw[localarc,preaction={draw=white,line width=3pt,-}] (Hv) -- (A2);
\draw[localarc] (Hv) -- (A4);
\end{scope}
\end{tikzpicture}
\caption{The graph $H$ for \zcref{fig:placement} with $p=2$. In $T$ and $U$, the matrix to the right of each internal node is its adjacency table, and the number below each leaf is its label. All maps are identity maps. Each box groups the target nodes (circles) and active ports (squares) at one node of $T$. Black arrows are local arcs. Blue arrows join matching ports. Suppressing the $16$ ports and identifying $\hat x_i$ with $x_i$ recovers $U$.}
\label{fig:port-graph}
\end{figure}

In the example of \zcref{fig:port-graph}, we encode the same graph $G$ with $E(G)=\{x_1x_3,x_2x_4\}$ using two labels on $T$ and one on $U$.

\begin{claim}\label{clm:port-layout}
Let $U$ be a layout of $G$ with ordered children. There exist consistent local choices on $T$ representing $U$ if and only if
$\lambda_U(X)\le p$ for every cluster $X$ of $T$.
In this case the choices can realize any prescribed class encoding on $U$ with $b$ labels.
\end{claim}
\begin{clproof}
$(\Rightarrow)$ Suppose that consistent local choices represent $U$. For each node $u$ of $U$, let $\pi(u)$ be the node of $T$ hosting its target position. This placement fixes every leaf. We fix an edge $ts$ of $T$. For every edge $uv$ of $U$ routed through $ts$, the nodes $\pi(u)$ and $\pi(v)$ lie in different components of $T-ts$. The path in $H$ corresponding to $uv$ must therefore use a matched pair of ports across $ts$. The paths corresponding to distinct edges of $U$ share no ports, so they use distinct pairs. Since at most $p$ pairs are available across $ts$, the congestion of $ts$ is at most $p$. The separation bounds follow from \zcref{lem:routing}.

$(\Leftarrow)$ Suppose that $\lambda_U(X)\le p$ for every cluster $X$ of $T$. By \zcref{lem:routing}, there is a placement with at most $3p+1$ nodes in each fiber and at most $p$ routes through each input edge. We assign the nodes of each fiber to distinct target positions. We number the routes crossing each input edge, join successive ports along each route, and connect the ends of the route to the two target positions. A route of length zero uses a single local edge between target positions. This gives a subdivision of $U$. We copy the prescribed labels, maps, and tables to the corresponding target positions.
\end{clproof}

We now show how to check whether the class encodings on $T$ and $U$ define the same graph on their common leaf set. We encode adjacency values by reachability in directed graphs $Q_e(R)$ for $e\in\{0,1\}$ and $R\in\{T,H\}$, using $w$ labels for $T$ and $b$ for $H$. For the construction of $Q_e(R)$, we regard each edge of $T$ as an arc directed from parent to child.

For each arc $g=u\to v$ of $R$, we call $\kappa=(u,g)$ its \emph{upper incidence} and $\theta=(v,g)$ its \emph{lower incidence}. Thus $\kappa$ is a child incidence at $u$ and $\theta$ is the parent incidence at $v$. We create four vertices $\kappa_i^\uparrow,\kappa_i^\downarrow,\theta_i^\uparrow,\theta_i^\downarrow$ for each label $i$ and add the arcs $\theta_i^\uparrow\to\kappa_i^\uparrow$ and $\kappa_i^\downarrow\to\theta_i^\downarrow$. The vertices for an incidence at a node $z$ are carried by $z$ if $R=T$ and by the input node hosting $z$ if $R=H$.

At a binary node let $\alpha,\beta$ be its left and right child incidences, $\varphi_\alpha,\varphi_\beta$ the corresponding maps, and $M$ its adjacency table. We connect each child incidence $h\in\{\alpha,\beta\}$ to the parent incidence $\theta$ (if present) by adding the following two arcs for each label $i$
\[
 h_i^\uparrow\to\theta_{\varphi_h(i)}^\uparrow
 \qquad\text{and}\qquad
 \theta_{\varphi_h(i)}^\downarrow\to h_i^\downarrow .
\]
We use the same two arcs at a port, with its sole child incidence and the identity map. We also use the adjacency table at every binary node, including the root, to add the arcs
\[
 \alpha_i^\uparrow\to \beta_j^\downarrow
 \qquad\text{and}\qquad
 \beta_j^\uparrow\to \alpha_i^\downarrow
 \qquad\text{whenever } M(i,j)=e.
\]
These are all the arcs. We set $s_R(x)=\theta_i^\uparrow$ and $t_R(x)=\theta_i^\downarrow$ for a leaf $x$ with label $i$ and incidence~$\theta$.

\begin{figure}[t]
\centering
\begin{tikzpicture}[
  font=\small,
  inc/.style={inner xsep=1pt,inner ysep=1.4pt},
  terminal/.style={inc,draw=black!55,rounded corners=2pt,inner xsep=3pt,inner ysep=2.5pt},
  qarc/.style={-{Stealth[length=4.5pt,width=3.6pt]},line width=0.55pt,draw=black!65},
  focus/.style={text=colA!72!black},
  focusstep/.style={qarc,draw=colA!85!black,line width=1.1pt},
  focusterm/.style={terminal,focus,draw=colA!85!black,fill=colA!7,line width=0.7pt}]
\foreach \y/\i/\a/\b/\p/\q/\c/\d in
  {0/1/1/2/s/t/3/4,-1.72/2/1/2/s/t/3/4,
   -3.44/1/3/4/t/s/1/2,-5.16/2/3/4/t/s/1/2}{
  \begin{scope}[yshift=\y cm]
  \ifdim\y pt=0pt
    \tikzset{main/.style={focus},through/.style={focusstep},endpt/.style={focusterm}}
  \else
    \tikzset{main/.style={},through/.style={qarc},endpt/.style={terminal}}
  \fi
  \node[inc,main] (A) at (-2.98,0) {$[\p,\rho]_{\i}^{\uparrow}$};
  \node[inc,main] (B) at (-1.00,0) {$[\rho,\p]_{\i}^{\uparrow}$};
  \node[inc,main] (C) at ( 1.00,0) {$[\rho,\q]_{\i}^{\downarrow}$};
  \node[inc,main] (D) at ( 2.98,0) {$[\q,\rho]_{\i}^{\downarrow}$};
  \draw[through] (A) -- (B);
  \draw[through] (B) -- (C);
  \draw[through] (C) -- (D);
  \foreach \dy/\j/\m/\n in {0.37/1/\a/\c,-0.37/2/\b/\d}{
    \ifnum\i=\j
      \node[endpt] (start) at (-6.94,\dy) {$s_T(x_{\m})$};
      \node[endpt] (finish) at (6.94,\dy) {$t_T(x_{\n})$};
      \tikzset{branch/.style={through},notation/.style={main}}
    \else
      \node[inc] (start) at (-6.94,\dy) {$[x_{\m},\p]_{\i}^{\uparrow}$};
      \node[inc] (finish) at (6.94,\dy) {$[x_{\n},\q]_{\i}^{\downarrow}$};
      \tikzset{branch/.style={qarc},notation/.style={}}
    \fi
    \node[inc,notation] (L) at (-4.96,\dy) {$[\p,x_{\m}]_{\i}^{\uparrow}$};
    \node[inc,notation] (R) at ( 4.96,\dy) {$[\q,x_{\n}]_{\i}^{\downarrow}$};
    \draw[branch] (start) -- (L);
    \draw[branch] (L) -- (A);
    \draw[branch] (D) -- (R);
    \draw[branch] (R) -- (finish);
  }
  \end{scope}
}
\foreach \y in {-0.86,-2.58,-4.30}
  \draw[black!20] (-7.56,\y) -- (7.56,\y);
\node[font=\footnotesize,text=colA!72!black] at (0,0.48) {$M_\rho(1,1)=1$};
\end{tikzpicture}
\caption{The entire graph $Q_1(T)$ for the encoding in \zcref{fig:port-graph}. For adjacent nodes $a,b$ of $T$, $[a,b]$ denotes the incidence at $a$ of the arc joining them. Boxes indicate the vertices for the stored leaf labels. The blue path from $s_T(x_1)=[x_1,s]_1^\uparrow$ to $t_T(x_3)=[x_3,t]_1^\downarrow$ turns at the root $\rho$, whose table is $M_\rho$.}
\label{fig:adjacency-graph}
\end{figure}
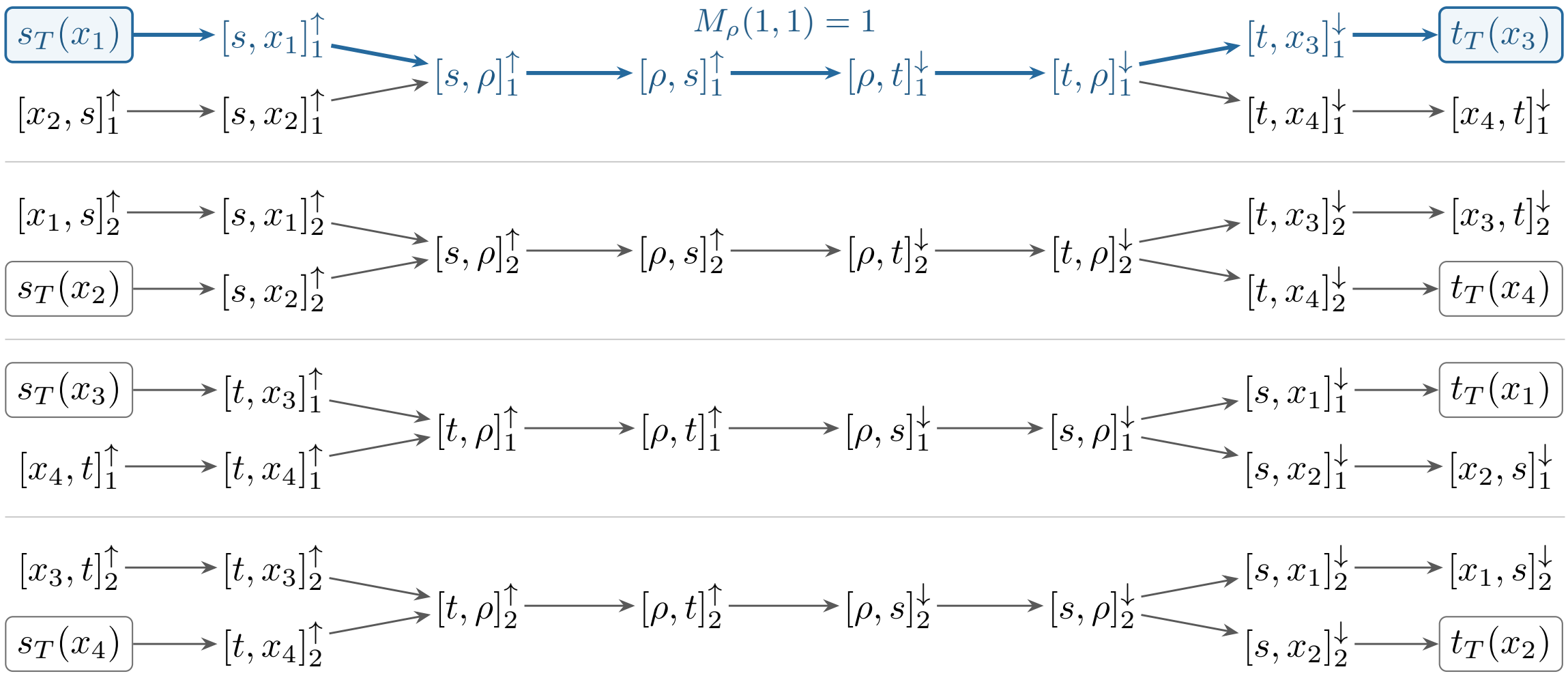

In \zcref{fig:adjacency-graph} only the root table contains ones, all on its diagonal. From $s_T(x_1)$ we can thus reach $t_T(x_3)$ with label $1$ but not $t_T(x_4)$ with label $2$.

\begin{claim}\label{clm:adjacency-path}
Let $R\in\{T,H\}$ and $e\in\{0,1\}$. We assume in the case $R=H$ that $H$ is connected and has exactly one root. For any two leaves $x,y$ of $R$, there is a directed path from $s_R(x)$ to $t_R(y)$ in $Q_e(R)$ if and only if $x\ne y$ and the encoding on $R$ assigns adjacency value $e$ to the pair $x,y$.
\end{claim}
\begin{clproof}
$(\Rightarrow)$ Suppose there is a directed path from $s_R(x)$ to $t_R(y)$. Arcs between $\uparrow$-vertices lead towards the root, those between $\downarrow$-vertices lead away from it, and no arc goes from $\downarrow$ to $\uparrow$. Thus $Q_e(R)$ is acyclic, and the path turns exactly once, crossing between two child incidences. Hence $x\ne y$ and the turn occurs at their lowest common ancestor. Reading the ascent forwards and the descent backwards gives the labels of $x$ and $y$ at the respective children. The turn implies that the corresponding table entry is $e$.

$(\Leftarrow)$ Suppose $x\ne y$ and their adjacency value is $e$. The label maps determine the ascent from $s_R(x)$ and, in reverse, the descent to $t_R(y)$. The table entry $e$ at the lowest common ancestor of $x$ and $y$ provides the arc joining these two paths.
\end{clproof}

We form a \emph{comparison graph} for each $e\in\{0,1\}$ from disjoint copies of $Q_e(T)$ and $Q_{1-e}(H)$. We add the arc $t_T(x)\to s_H(\hat x)$ and a marked arc $t_H(\hat x)\to s_T(x)$ for every leaf $x$ of $T$. We count traversals of marked arcs with multiplicity.

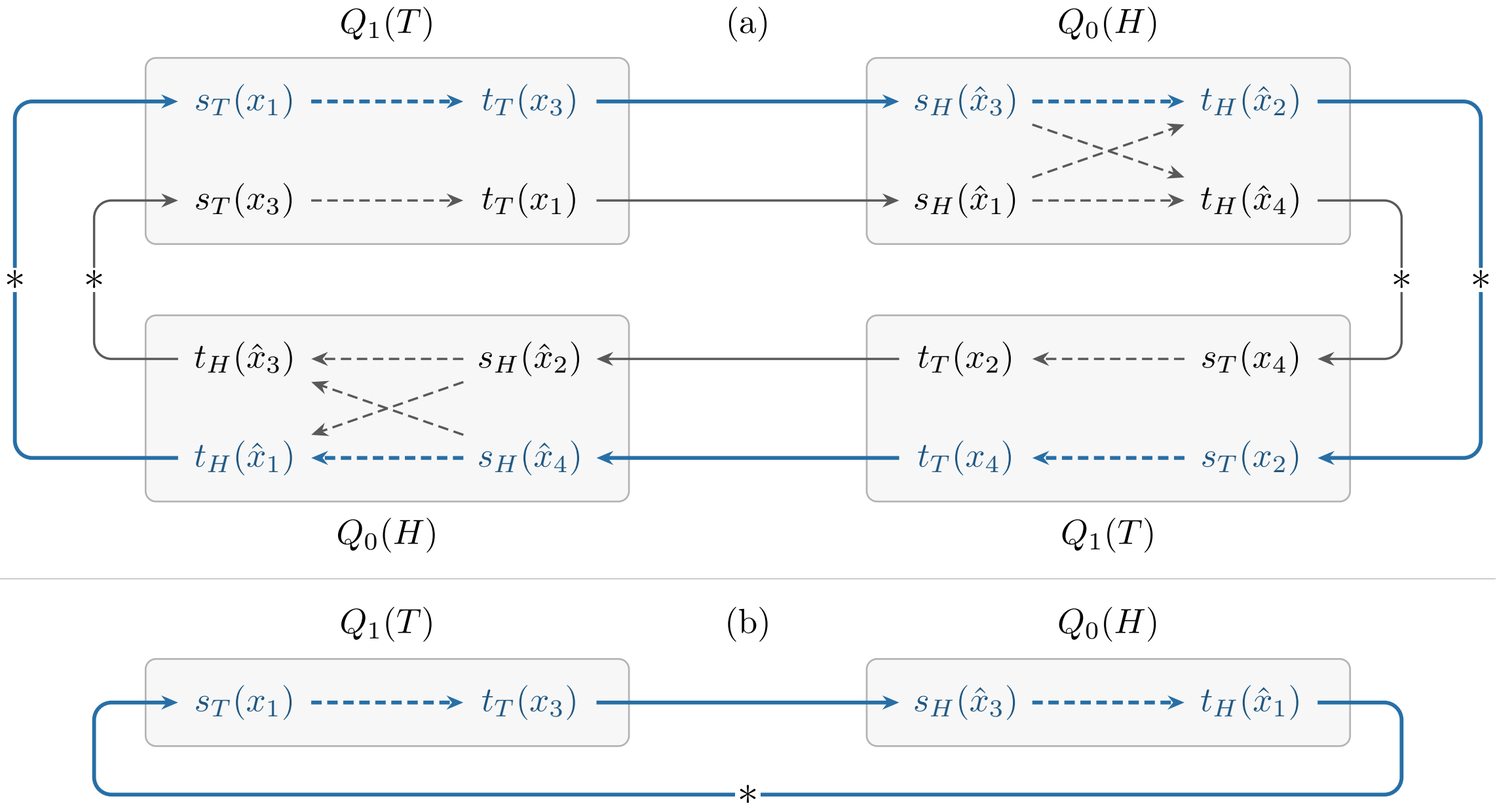
\begin{figure}[t]
\centering
\begin{tikzpicture}[
  font=\small,
  sidebox/.style={rounded corners=3pt,draw=black!30,fill=black!3,line width=0.5pt},
  term/.style={inner sep=2pt,minimum width=1.33cm,minimum height=0.56cm},
  onwalk/.style={term,text=colA!70!black},
  link/.style={-{Stealth[length=4.8pt,width=4pt]},line width=0.65pt,draw=black!65},
  walk/.style={link,draw=colA!90!black,line width=1.1pt},
  inside/.style={dash pattern=on 3pt off 1.6pt},
  starlabel/.style={fill=white,inner sep=0.6pt,text=black,font=\large}]
\foreach \xl/\xr in {-6.08/-1.20,1.20/6.08}{
  \draw[sidebox] (\xl,0.44) rectangle (\xr,-1.44);
  \draw[sidebox] (\xl,-2.16) rectangle (\xr,-4.04);
}
\node at (-3.64,0.78) {$Q_1(T)$};
\node at ( 3.64,0.78) {$Q_0(H)$};
\node at (-3.64,-4.38) {$Q_0(H)$};
\node at ( 3.64,-4.38) {$Q_1(T)$};
\node at (0,0.78) {(a)};
\foreach \y/\a/\b/\c/\d/\styleofnode/\styleofarc/\bend in
  {0/1/3/2/4/onwalk/walk/7.40,-1/3/1/4/2/term/link/6.60}{
  \node[\styleofnode] (ts\a) at (-5.08,\y) {$s_T(x_{\a})$};
  \node[\styleofnode] (td\b) at (-2.20,\y) {$t_T(x_{\b})$};
  \node[\styleofnode] (hs\b) at ( 2.20,\y) {$s_H(\hat x_{\b})$};
  \node[\styleofnode] (hd\c) at ( 5.08,\y) {$t_H(\hat x_{\c})$};
  \node[\styleofnode] (ts\c) at ( 5.08,{-3.60-\y}) {$s_T(x_{\c})$};
  \node[\styleofnode] (td\d) at ( 2.20,{-3.60-\y}) {$t_T(x_{\d})$};
  \node[\styleofnode] (hs\d) at (-2.20,{-3.60-\y}) {$s_H(\hat x_{\d})$};
  \node[\styleofnode] (hd\a) at (-5.08,{-3.60-\y}) {$t_H(\hat x_{\a})$};
  \draw[\styleofarc,inside] (ts\a) -- (td\b);
  \draw[\styleofarc] (td\b) -- (hs\b);
  \draw[\styleofarc,inside] (hs\b) -- (hd\c);
  \draw[\styleofarc,rounded corners=5pt] (hd\c.east) -- (\bend,\y)
    -- (\bend,{-3.60-\y}) -- (ts\c.east);
  \draw[\styleofarc,inside] (ts\c) -- (td\d);
  \draw[\styleofarc] (td\d) -- (hs\d);
  \draw[\styleofarc,inside] (hs\d) -- (hd\a);
  \draw[\styleofarc,rounded corners=5pt] (hd\a.west) -- (-\bend,{-3.60-\y})
    -- (-\bend,\y) -- (ts\a.west);
  \foreach \x in {-\bend,\bend}
    \node[starlabel] at (\x,-1.80) {$\ast$};
}
\foreach \a/\b in {3/4,1/2,2/1,4/3}
  \draw[link,inside] (hs\a) -- (hd\b);
\draw[black!20] (-7.55,-4.82) -- (7.55,-4.82);
\node at (0,-5.28) {(b)};
\node at (-3.64,-5.28) {$Q_1(T)$};
\node at ( 3.64,-5.28) {$Q_0(H)$};
\draw[sidebox] (-6.08,-5.63) rectangle (-1.20,-6.51);
\draw[sidebox] ( 1.20,-5.63) rectangle ( 6.08,-6.51);
\node[onwalk] (newts) at (-5.08,-6.07) {$s_T(x_1)$};
\node[onwalk] (newtd) at (-2.20,-6.07) {$t_T(x_3)$};
\node[onwalk] (newhs) at ( 2.20,-6.07) {$s_H(\hat x_3)$};
\node[onwalk] (newhd) at ( 5.08,-6.07) {$t_H(\hat x_1)$};
\draw[walk,inside] (newts) -- (newtd);
\draw[walk] (newtd) -- (newhs);
\draw[walk,inside] (newhs) -- (newhd);
\draw[walk,rounded corners=5pt] (newhd.east) -- (6.60,-6.07)
  -- (6.60,-7.00) -- (-6.60,-7.00) -- (-6.60,-6.07) -- (newts.west);
\node[starlabel] at (0,-7.00) {$\ast$};
\end{tikzpicture}
\caption{The comparison graph for $e=1$. Dashed arrows represent paths within $Q_1(T)$ or $Q_0(H)$. Solid arrows join the two graphs, with $\ast$ on each marked arc. (a) For the encodings in \zcref{fig:port-graph}, each graph is drawn in two boxes showing all reachable start--end pairs. The blue closed walk uses two marked arcs. (b) After changing only the table at $u$ to $(0)$, we show a closed walk with one marked arc.}
\label{fig:comparison-graph}
\end{figure}

\begin{claim}\label{clm:encoding-equality}
Suppose that $H$ is connected and has exactly one root. Its encoding defines $G$ under the identification $\hat x=x$ if and only if neither comparison graph contains a closed directed walk with exactly one marked arc.
\end{claim}
\begin{clproof}
$(\Rightarrow)$ Suppose both encodings define $G$. A closed walk with exactly one marked arc in the comparison graph for $e$ would have the form
\[
 s_T(x)\leadsto t_T(y)\to s_H(\hat y)
       \leadsto t_H(\hat x)\xrightarrow{\text{marked}}s_T(x).
\]
Indeed, starting just after the marked arc, we cross between the two copies exactly once in each direction. By \zcref{clm:adjacency-path}, $x\ne y$ and the two paths give opposite adjacency values for the same pair, a contradiction.

$(\Leftarrow)$ Suppose neither comparison graph contains such a walk. If the encodings differ on distinct leaves $x,y$, let $e$ be their adjacency value on $T$. Then $\hat x,\hat y$ have value $1-e$ on $H$. By \zcref{clm:adjacency-path}, both paths in the display exist, giving a closed walk with exactly one marked arc, a contradiction.
\end{clproof}

In \zcref{fig:comparison-graph}(a) the two encodings define the same graph, yet $x_1,x_3,x_2,x_4,x_1$ gives a closed walk with two marked arcs. We follow the blue path of \zcref{fig:adjacency-graph} and cross to $s_H(\hat x_3)$. Within $Q_0(H)$ we can reach $t_H(\hat x_2)$ but not $t_H(\hat x_1)$. In \zcref{fig:comparison-graph}(b) the new table at $u$ removes the edge $x_1x_3$ from the target encoding. We can now turn at $u$ to reach $t_H(\hat x_1)$ and return to $s_T(x_1)$ along a single marked arc.

Every arc of either comparison graph joins vertices carried by the same node of $T$ or by two adjacent nodes of $T$. Each input node carries one node of $T$ and $O(p+1)$ nodes of $H$, each of degree at most three. Thus the two comparison graphs together use $O(w+(p+1)b)$ vertices at each input node, and $O(\xi)$ vertices at a node and its children combined.

We process $T$ from the leaves upwards to test the conditions of \zcref{clm:port-layout,clm:encoding-equality}. For each node $t$, let $H_t$ be the subgraph of $H$ induced by the active positions in the subtree rooted at $t$. For each comparison graph, let $B_t$ be the set of vertices carried by $t$ and let $J_t$ be the subgraph induced by all vertices carried by nodes in this subtree. For simplicity, we suppress the dependence on the comparison graph in our notation. The boundaries of $H_t$ and $J_t$ are $W_t$ and $B_t$, respectively. Every arc entering or leaving either subgraph meets its boundary. 

A state at $t$ records the local choice at $t$ and the following data.
\begin{itemize}
\item We store a partition $\mathcal P_t$ of $W_t$. Two vertices belong to the same part if and only if they are connected in the underlying undirected graph of $H_t$. We also count the components of $H_t$ disjoint from $W_t$ and the target positions in $H_t$ designated as roots, capping both counts at two.
\item For each comparison graph and $j\in\{0,1\}$, we store a relation $\mathsf{Reach}_{t,j}$ on $B_t$. 
For $u,v\in B_t$, we have $(u,v)\in\mathsf{Reach}_{t,j}$ if and only if $J_t$ contains a directed walk from $u$ to $v$ using exactly $j$ marked arcs. We allow walks of length zero.
\end{itemize}
We call a state \emph{realizable} if it arises from consistent local choices in the subtree rooted at $t$ for which neither comparison graph has a closed walk in $J_t$ with exactly one marked arc.

For example, take $e=1$ and let $t$ be the parent of $x_3$ in \zcref{fig:port-graph}. Let $\kappa$ and $\theta$ be the upper and lower incidences of the arc $P_{t,x_3}^1\to P_{x_3,t}^1$ of $H$. In \zcref{fig:jt-walk}(a), the walk starts at $z_1=\kappa_1^\downarrow$ and enters $J_{x_3}$ at $z_1'=\theta_1^\downarrow$. It follows $Q_0(H)$ to $t_H(\hat x_3)$, crosses the marked arc to $z_2'=s_T(x_3)$, and returns to $B_t$ at $z_2=[t,x_3]_1^\uparrow$. Thus $(z_1',z_2')\in\mathsf{Reach}_{x_3,1}$ and $(z_1,z_2)\in\mathsf{Reach}_{t,1}$.

\begin{figure}[t]
\centering
\begin{tikzpicture}[
  font=\small,
  jtband/.style={rounded corners=3pt,line width=0.5pt,draw=black!32,fill=black!3},
  jtborderband/.style={jtband,draw=colA!53,fill=colA!5},
  jtpoint/.style={circle,fill=colA!82!black,inner sep=0pt,minimum size=4.2pt},
  jtid/.style={text=colA!70!black,inner sep=1pt},
  jtstep/.style={-{Stealth[length=4.6pt,width=4pt]},draw=colA!90!black,line width=1pt},
  jtwalk/.style={jtstep,shorten >=1.3pt,shorten <=0.6pt},
  jtpair/.style={jtid,rounded corners=2pt,draw=colA!80!black,fill=white,
    line width=0.65pt,inner xsep=4pt,inner ysep=3pt}]
\node at (0,0.82) {(a) Walk in $J_t$};
\draw[jtborderband] (-4.08,0.42) rectangle (4.08,-0.42);
\draw[jtband] (-4.08,-1.00) rectangle (4.08,-2.53);
\node at (0,0) {$B_t$};
\node at (0,-1.31) {$B_{x_3}=V(J_{x_3})$};
\node[jtpoint] (U) at (-3.30,0) {};
\node[jtpoint] (V) at ( 3.30,0) {};
\node[jtid,right=4pt of U] {$z_1$};
\node[jtid,left=4pt of V] {$z_2$};
\node[jtpoint] (A) at (-3.30,-1.81) {};
\node[jtpoint] (D) at (-1.56,-1.81) {};
\node[jtpoint] (F) at ( 0.55,-1.81) {};
\node[jtpoint] (B) at ( 3.30,-1.81) {};
\node[jtid,below=3pt of A] {$z_1'$};
\node[jtid,below=3pt of D] {$\eta_1^\downarrow$};
\node[jtid,below=3pt of F] {$t_H(\hat x_3)$};
\node[jtid,below=3pt of B,xshift=-6pt] {$z_2'=s_T(x_3)$};
\draw[jtwalk] (U) -- (A);
\draw[jtwalk] (A) -- (D);
\draw[jtwalk] (D) -- (F);
\draw[jtwalk] (F) -- node[above=0.5pt,inner sep=1pt,text=black,font=\large] {$\ast$} (B);
\draw[jtwalk] (B) -- (V);
\draw[black!22] (4.47,1.04) -- (4.47,-2.53);
\begin{scope}[xshift=8.13cm]
\node at (0,0.82) {(b) Corresponding path in $L$};
\node[jtpair] (U0) at (-2.34,0) {$(z_1,0)$};
\node[jtpair] (V1) at ( 2.34,0) {$(z_2,1)$};
\node[jtpair] (A0) at (-2.34,-1.81) {$(z_1',0)$};
\node[jtpair] (B1) at ( 2.34,-1.81) {$(z_2',1)$};
\draw[jtstep] (U0) -- (A0);
\draw[jtstep] (A0) -- node[above=2pt,text=black,font=\footnotesize] {$\mathsf{Reach}_{x_3,1}$} (B1);
\draw[jtstep] (B1) -- (V1);
\end{scope}
\end{tikzpicture}
\caption{A walk witnessing $(z_1,z_2)\in\mathsf{Reach}_{t,1}$ for $e=1$, where $z_1=\kappa_1^\downarrow$ is a vertex of $Q_0(H)$ and $z_2=[t,x_3]_1^\uparrow$ is a vertex of $Q_1(T)$. (a) Both endpoints lie in $B_t$. Here $\eta$ is the child incidence at the port $P_{x_3,t}^1$, and $\ast$ indicates the marked arc. (b) In the auxiliary graph $L$ constructed in the proof of \zcref{clm:state-merge}, a single arc represents the subwalk inside $J_{x_3}$.}
\label{fig:jt-walk}
\end{figure}
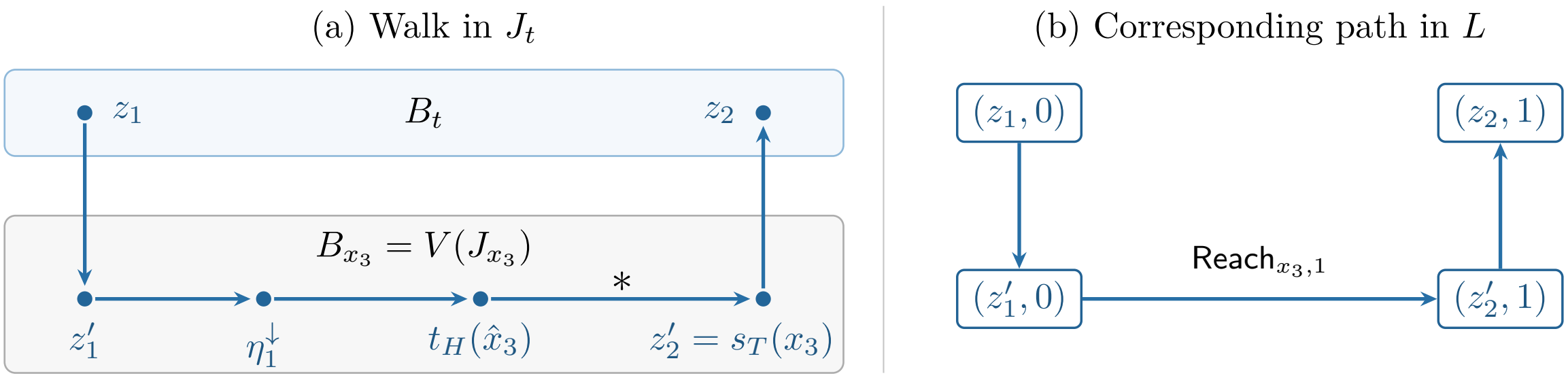

\begin{claim}\label{clm:state-merge}
Given a local choice at a node $t$ of $T$ and one realizable state at each child of $t$, we can decide in time polynomial in $\xi$ whether they combine to give a realizable state at $t$ and, if so, compute that state. The result is independent of which realizations of the child states are used.
\end{claim}
\begin{clproof}
Let $S$ be the set of children of $t$. We reject the combination if the local choices at $t$ and $s$ are inconsistent for some $s\in S$. Otherwise, for the correctness proof, we fix an arbitrary realization of each child state.

We first compute $\mathcal P_t$. Let $Z=W_t\cup\bigcup_{s\in S}W_s$. Initially, the graphs $H_s$ are disjoint and the vertices of $W_t$ are isolated. The corresponding partition of $Z$ consists of the parts of all $\mathcal P_s$ and the singletons $\{v\}$ for $v\in W_t$. We obtain $H_t$ by adding the arcs in $A_t\cup\bigcup_{s\in S}C_{ts}$. For each such arc, we merge the parts containing its endpoints if they are distinct. The parts of the resulting partition $\mathcal P$ are therefore the nonempty intersections of the components of $H_t$ with $Z$. Hence
\[
  \mathcal P_t=\{P\cap W_t\mid P\in\mathcal P,\ P\cap W_t\ne\varnothing\}.
\]
Each component of $H_s$ disjoint from $W_s$ remains a component of $H_t$, since no new arc meets it. These are exactly the components of $H_t$ disjoint from $Z$. Thus, to count the components disjoint from $W_t$, we add the number of parts of $\mathcal P$ disjoint from $W_t$ to the sum of the corresponding child counts. We sum the child root counts and add the number of roots in $W_t$. We cap both totals at two.

We next consider each comparison graph separately. Let $B=B_t\cup\bigcup_{s\in S}B_s$. Every arc of $J_t$ outside the child subgraphs $J_s$ has an endpoint in $B_t$ and both endpoints in $B$. The local choices at $t$ and its children determine all these arcs.

We construct a directed graph $L$ on $B\times\{0,1\}$ in which the second coordinate counts traversals of marked arcs. For $j\in\{0,1\}$, we add the arcs
\[
  (u,i)\to(v,i+j) \qquad (i\in\{0,1\},\ i+j\le 1)
\]
whenever $(u,v)\in\mathsf{Reach}_{s,j}$ for some $s\in S$. For each arc $u\to v$ of $J_t$ with an endpoint in $B_t$, we add the same arcs with $j=1$ if the arc is marked and $j=0$ otherwise.

For $u,v\in B$ and $j\in\{0,1\}$, the vertex $(v,j)$ is reachable from $(u,0)$ in $L$ if and only if $J_t$ contains a directed walk from $u$ to $v$ with exactly $j$ marked arcs. Indeed, each arc arising from a child relation expands to a walk in $J_s$ with the indicated number of marked arcs. Conversely, in a walk in $J_t$ from $u$ to $v$, every maximal subwalk of positive length contained in a child graph $J_s$ has both endpoints in $B_s$. If the walk uses at most one marked arc, we can replace each such subwalk by the arc of $L$ given by the corresponding child relation, keeping track of the number of marked arcs traversed so far.

Since the child states are realizable, a closed walk in $J_t$ with exactly one marked arc must use an arc outside the child graphs and hence visit $B_t$. We may start the walk at such a vertex. Thus we detect all such walks by testing whether $(u,1)$ is reachable from $(u,0)$ in $L$ for some $u\in B$. We reject the combination if this holds for either comparison graph. Otherwise, we obtain $\mathsf{Reach}_{t,j}$ for each comparison graph by restricting the reachability test to endpoints $u,v\in B_t$.

All computations use only the given states and the local choice at $t$, so the result is independent of the child realizations. For a leaf we use the same procedure with $S=\varnothing$. Since $|Z|$ and $|B|$ are $O(\xi)$, computing the partition and the transitive closure of each graph $L$ takes $O(\xi^3)$ time.
\end{clproof}

At each node we enumerate all local choices and all combinations of child entries. Induction from the leaves using \zcref{clm:state-merge} shows that we obtain exactly the realizable states at each node. We keep one entry per state, with backpointers to one choice of child entries that produces it.

At the root $t$ of $T$ we accept if some entry records exactly one root and one connected component of $H$. To test connectivity, we check that the number of parts of $\mathcal P_t$ plus the stored number of components disjoint from $W_t$ equals one. The local choices for an accepting entry therefore represent a layout $U$. By \zcref{clm:port-layout}, $U$ satisfies all the separation bounds. By \zcref{clm:encoding-equality}, its encoding defines $G$. Since the encoding uses $b$ labels, \zcref{lem:class-encoding} gives $\wdt(U)\le b$.

Conversely, by the same lemma, any feasible layout admits a class encoding of $G$ with $b$ labels once we order its children arbitrarily. By \zcref{clm:port-layout} we can realize this layout and encoding by local choices, and by \zcref{clm:encoding-equality} neither comparison graph contains a closed walk with exactly one marked arc. Thus these choices give an accepting entry. Following the backpointers recovers the layout and its encoding.

There are $O(p+1)$ positions at an input node $t$. Since each position has degree at most three, listing its neighbors, directions and order uses $O(\log(p+2))$ bits per position. The local topology and the partition $\mathcal P_t$ thus each use $O((p+1)\log(p+2))$ bits. The leaf labels, class maps and adjacency tables use $O((p+1)b^2)$ further bits. For each comparison graph, $B_t$ has $O(w)$ vertices from $T$ and $O((p+1)b)$ from $H$. Storing $\mathsf{Reach}_{t,0}$ and $\mathsf{Reach}_{t,1}$ explicitly on $B_t$ uses $O((w+(p+1)b)^2)$ bits, which is $O(\xi^2)$. This relation storage accounts for the quadratic term in the exponent. Thus a node has at most $2^{O(\xi^2)}$ entries. Enumerating a local choice and up to two child entries gives at most $2^{O(\xi^2)}$ combinations. By \zcref{clm:state-merge}, we process each combination in time polynomial in $\xi$. Duplicate states can be collected in a trie on their bit representations. There are $2n-1$ input nodes, which gives the claimed time including backtracking.
\end{proof}

\subsection{Proofs of Theorems~\ref{thm:cw} and~\ref{thm:mw}}

\begin{proof}[Proof of \zcref{thm:mw}]
We order the vertices $v_1,\ldots,v_n$ and write $G_i$ for the subgraph induced by the first $i$. We store the adjacency matrix of $G$, which takes $O(n^2)$ time to construct. At each successful step we keep a layout of $G_i$ and its class encoding using $k$ labels. For $G_1$ we give the single leaf label $1$.

To insert $v_i$, we make the old root and the new leaf the two children of a new root. We construct a class encoding of the resulting layout $T$ with $2k$ labels. Each old leaf $x$ with label $a$ receives the pair $(a,\varepsilon)$, where $\varepsilon$ is $1$ if $x$ is adjacent to $v_i$ and $0$ otherwise. At each old internal node we replace each child map $g$ by $(a,\varepsilon)\mapsto(g(a),\varepsilon)$. At an old internal node the adjacency table reads only the first coordinates. At the new root its table tests the second coordinate on the old side, and its two class maps send every label to a single root label. The new leaf can use any one label. Thus the encoding preserves adjacency within $G_{i-1}$ and gives each old vertex the prescribed adjacency to $v_i$. Constructing the leaf labels, class maps, and adjacency tables takes $O(k^2 i)$ time.

We apply \zcref{prop:boundedsearch} to this encoding with $w=2k$, $b=k$, and $p=p(k,2k)$. Every cluster of $T$ has cut rank at most $2k$ in $G_i$. If $G_i$ has a layout of width at most $k$, then \zcref{thm:normal} guarantees one satisfying all the separation bounds. The search returns such a layout and its class encoding for the next step.

If the search fails, then $\mw(G_i)>k$, and we conclude $\mw(G)>k$ because module-width does not increase when passing to induced subgraphs.

With $p(k,2k)=O(k^4)$, the parameter $\xi=(p+1)(w+b+1)$ in \zcref{prop:boundedsearch} is $O(k^5)$. The search at step $i$ takes $2^{O(k^{10})}i$ time. Summing over the vertices gives $2^{O(k^{10})}n^2$ time, including the construction of all input encodings. If every step succeeds, the last layout has width at most~$k$. 
\end{proof}

\begin{proof}[Proof of \zcref{thm:cw}]
We apply \zcref{thm:mw} to $G$ and $k$. If $\mw(G)>k$, then $\cw(G)>k$ by \zcref{prop:rao}. Otherwise, we obtain a layout of $G$ of width at most $k$. By \zcref{prop:rao}, we can convert this layout into a $2k$-expression for $G$ in $O(k^2n^2)$ additional time.
\end{proof}

We can also avoid iterative compression by using the rank-width approximation algorithm of Oum and Seymour~\cite{OS}.
Since rank-width is at most module-width, this algorithm either certifies that $\mw(G)>k$ or yields an input layout $T$ in which every cluster has cut rank at most $3k+1$.
In the latter case, we run the dynamic program in \zcref{sec:bounded-dp} only once.
By \zcref{lem:matrix-bases}, we can take $w=2^{3k+1}$ in \zcref{prop:boundedsearch}, which gives a running time doubly exponential in $k$.

For fixed $k$, both problems in \zcref{thm:cw,thm:mw} can be solved in almost-linear time $O_k(n^{1+o(1)})+O(m)$, where $m$ is the number of edges and the input is given by adjacency lists.
Within this time, the exact rank-width algorithm of Korhonen and Soko{\l}owski~\cite[Theorem~1.1 and Lemma~8.4]{KS} either certifies that the rank-width of $G$ exceeds $k$ or returns an annotated rank decomposition of width at most $k$.
We root the decomposition by subdividing an edge. For each proper cluster $S$, the annotations give one representative per distinct $S$-external neighborhood, so $2^k$ labels suffice by \zcref{lem:matrix-bases}.
The representative maps toward the root give the class maps. To fill the adjacency table at an internal node, we map each representative of the left child to its representative outside the right child cluster and read its adjacencies from the table for that cut. At the root, we use the table for the subdivided edge directly and map all labels to a single class.

This gives the input encoding in $O(4^kn)$ time. By \zcref{thm:normal}, a single application of \zcref{prop:boundedsearch} with $w=2^k$, $b=k$, and $p=p(k,k)$ suffices and takes $2^{2^{O(k)}}n$ time.
The tables and maps of the returned encoding specify which pairs of classes to join and which classes to merge in the proof of \zcref{prop:rao}. We can therefore construct the $2k$-expression in $O(k^2n)$ additional time.

\section*{Declaration of AI use}
The idea of using module-width to approximate clique-width arose in discussions with ChatGPT Astra 6.2. Pursuing this idea led to an exact FPT algorithm for module-width.
The initial algorithm ran in time $f(k)n^{O(1)}$ and used MSO model checking to find a layout of width at most $k$ satisfying the separation bound for every cluster of the input layout.
The author then proposed using dynamic programming for this search. The resulting algorithm initially had a doubly exponential dependence on $k$. ChatGPT Astra 6.2 subsequently reduced the running time to $2^{O(k^{10})}n^2$.

In further discussions with ChatGPT Astra 6.2, the author explored whether the running time could be reduced to $2^{O(k)}n^{O(1)}$. Even improving the separation bound in \zcref{thm:normal} appears to require a new idea.

As this paper neared completion, the author had a series of discussions with ChatGPT Astra 6.3 and Claude Opus 5.5 about whether clique-width admits an exact FPT algorithm.
These exchanges led to the key steps in a proof that deciding whether $\cw(G)\le k$ is NP-complete for every fixed $k\ge 7$.
The author and Myounghwan Lee are preparing a separate paper on this result.
Stefan Szeider~\cite{Szeider} recently showed that the problem is solvable in polynomial time for every fixed $k\le 6$.
Together, these results establish a dichotomy for clique-width recognition for every fixed $k$, resolving a question highlighted by Corneil, Habib, Lanlignel, Reed, and Rotics~\cite{CHLRR}.

The author takes full responsibility for the content of this paper.

\providecommand{\bysame}{\leavevmode\hbox to3em{\hrulefill}\thinspace}
\providecommand{\MR}{\relax\ifhmode\unskip\space\fi MR }
\providecommand{\MRhref}[2]{%
  \href{http://www.ams.org/mathscinet-getitem?mr=#1}{#2}
}
\providecommand{\href}[2]{#2}

\end{document}